\documentclass[11pt,a4paper]{article}
\usepackage[margin=24mm,vmargin=22mm]{geometry}
\usepackage[T1]{fontenc}
\usepackage{lmodern,microtype}
\usepackage{mathtools,amssymb,amsthm}
\providecommand{\coloneq}{\coloneqq}
\usepackage{booktabs}
\usepackage[numbers,square]{natbib}
\usepackage[hidelinks]{hyperref}

\makeatletter
\DeclareRobustCommand{\manycite}[1]{%
	\begingroup
	\citetext{%
		\def\manycite@sep{}%
		\@for\manycite@entry:=#1\do{%
			\manycite@sep
			\expandafter\manycite@item\manycite@entry
			\def\manycite@sep{, }%
		}%
	}%
	\endgroup
}
\newcommand{\manycite@item}[2]{%
	\citenum{#1}%
	\if\relax\detokenize{#2}\relax
	\else\space(#2)\fi
}
\makeatother
\makeatletter
\NewCommandCopy{\originalcite}{\cite}
\DeclareRobustCommand{\cite}{%
	\@ifnextchar[{\cite@withlocator}{\originalcite}%
}
\def\cite@withlocator[#1]{%
	\@ifnextchar[{\originalcite[#1]}{\cite@singlelocator{#1}}%
}
\newcommand{\cite@singlelocator}[2]{\manycite{{#2}{#1}}}
\makeatother

\newcommand{\NP}{\mathrm{NP}}
\newcommand{\coNP}{\mathrm{coNP}}
\newcommand{\FNP}{\mathrm{FNP}}
\newcommand{\SL}{\mathrm{SL}_2}
\newcommand{\F}{\mathbb F}
\newcommand{\bits}{\{0,1\}}
\newcommand{\Preimage}{\textnormal{\textsc{Preimage}}}
\DeclareMathOperator{\supp}{supp}

\newtheorem{theorem}{Theorem}[section]
\newtheorem{proposition}[theorem]{Proposition}
\newtheorem{corollary}[theorem]{Corollary}
\newtheorem{lemma}[theorem]{Lemma}
\newtheorem{claim}[theorem]{Claim}
\theoremstyle{definition}
\newtheorem{example}[theorem]{Example}
\title{Universality of bounded preimages in $\SL$}
\author{
	Ciaran Mullan\thanks{Adva Network Security GmbH, Berlin, Germany.
		Email: \texttt{cmullan1982@gmail.com}}
	\and
	Boaz Tsaban\thanks{Department of Mathematics,
		Bar-Ilan University, Ramat Gan 5290002, Israel.
		Email: \texttt{tsaban@math.biu.ac.il}}
}

\date{December 31, 2026}

\begin{document}
	\maketitle
	\begin{abstract}
Fix a prime number $p$.
		We study the problem of representing a prescribed target matrix in
the matrix group $\SL(\F_{p^n})$
		as a product of at most $\ell$ matrices chosen
		from a given generating pair of matrices.
We prove that every Boolean circuit can be encoded in a single entry
of a target matrix, so that its bounded preimages correspond
bijectively to the satisfying assignments of the circuit.
The constructions and both directions of the bijection take polynomial time in $n$.

The generating pair and the length bound depend only on the circuit size, and $n$ grows at most polynomially with that size.
		Consequently, the bounded preimage problem is $\NP$-complete
		for both unary and binary bounds.
		For unary bounds, the search problem is $\FNP$-complete,
		and the counting problem is $\#\mathrm P$-complete under
		parsimonious reductions.
	\end{abstract}


	\section{Introduction}
	\label{sec:introduction}

	\subsection{The problem}
	\label{subsec:motivation}

	Let $A_0$ and $A_1$ generate a finite group $G$.
	For each nonempty binary word $w=b_1\dotsm b_k$, let
	\[
	h(w)\coloneq A_{b_1}\dotsm A_{b_k}.
	\]
	A \emph{preimage} of an element $C\in G$ is a nonempty
	word $w$ with $h(w)=C$.

	The bounded preimage problem asks whether, given a generating
	pair, a target $C\in G$, and a positive integer $\ell$,
	there is a preimage of $C$ of length at most $\ell$.

	Equivalently, in the directed Cayley graph of $G$ with respect
	to the given pair, we ask whether there is a nonempty walk
	of length at most $\ell$ from the identity to $C$.
	In Cayley graph hashing, where $h(w)$ is the hash of the
	word $w$~\cite{Zemor,TZ}, the question is whether a prescribed
	hash value can be attained within the given length bound.

	We study this problem for $\SL(\F_{p^n})$, with $p$ fixed
	and $n$ varying.
	By Dinai's theorem, every target has a preimage of length
	bounded by a polynomial in $n$, uniformly in the generating
	pair (Section~\ref{subsec:diameter}).
	Despite this polynomial bound, we prove that deciding whether
	a prescribed length bound suffices is $\NP$-complete.

	Our main result is stronger.
	We show how to choose the generating pair and length bound
	in advance so that, by varying the target alone, its bounded
	preimages correspond bijectively, in polynomial time, to the
	accepting witnesses of any Boolean circuit up to a prescribed
	size.

	\subsection{Main results}
	\label{subsec:main-results}

	In our main results, the prime $p$ is fixed and the extension
	degree $n$ varies.
	An instance of the bounded preimage problem consists of
	an ordered generating pair $(A_0,A_1)$ of $\SL(\F_{p^n})$,
	a target $C\in\SL(\F_{p^n})$, and a positive integer $\ell$.
	The field is specified by a monic irreducible polynomial
	$f\in\F_p[X]$ of degree $n$
	(Section~\ref{subsec:validity}).
	Unless otherwise stated, the length bound is given in unary.

	We write $\bits^+$ for the set of nonempty binary words
	and call the preimages of $C$ of length at most $\ell$
	its \emph{bounded preimages}.
	Besides deciding whether such a preimage exists,
	we consider the problems of finding one and counting them.

	Our construction uses a square root of $-1$.
	Call $n$ \emph{admissible} if $-1$ is a square in $\F_{p^n}$.
	This holds for every $n$ if $p=2$ or $p\equiv1\pmod4$,
	and precisely for even $n$ if $p\equiv3\pmod4$.

	The size of a Boolean circuit over a fixed finite functionally
	complete basis is the total number of inputs, gates, and wires.
	The circuit description specifies the constant inputs and their
	values, and partitions the remaining inputs into $d$
	\emph{data inputs} and a list of \emph{witness inputs}.
	Write $\mathcal C(\omega,y)$ for the output on data $\omega$
	and witness $y$.

	\begin{theorem}[Universality]\label{thm:universality}
		Fix a prime $p$.
		For each sufficiently large admissible $n$, we can construct
		a generating pair $(A_0,A_1)$ of $\SL(\F_{p^n})$ and a length
		bound $\ell$ with the following property.

		For every Boolean circuit $\mathcal C$ of size at most
		$n^{1/8-o(1)}$ and every data string $\omega\in\bits^d$,
		we can construct a target $C\in\SL(\F_{p^n})$ and a bijection
		\[
		\{y:\mathcal C(\omega,y)=1\}
		\longleftrightarrow
		\{w\in\bits^+:|w|\le\ell,\ h(w)=C\}.
		\]
		Only the upper right entry of $C$ may depend on $\mathcal C$
		and $\omega$.
		Every word on the right has length $\ell$.
		All constructions and both directions of the bijection take
		polynomial time in $n$.
	\end{theorem}

	The construction in Section~\ref{subsec:common-pair}
	fixes even the numbers of zeros and ones in each bounded
	preimage.
	For circuits of size at most $s$ covered by the theorem,
	the varying entry of the target can be specified by
	$\Theta(s\log s)$ bits via a fixed injective affine map.
	These bits consist of the data followed by bits determined
	by the circuit.
	This number of bits is asymptotically optimal for such
	encodings (Proposition~\ref{prop:universal-lower}).

	The generators can also be described by fixed rational formulas.
	For circuits of size at most $s$ and any fixed $\varepsilon>0$,
	we can take $n=O_{p,\varepsilon}(s^{8+\varepsilon})$ and use
	two fixed rational formulas in a square root of $-1$ and a
	bounded number of Frobenius conjugates of one field element
	(Section~\ref{subsec:fixed-formulas}).
	A single pair of matrices over the algebraic closure of
	$\F_p$ cannot generate the groups for unbounded $n$, since
	its entries lie in a finite subfield.

	\begin{corollary}\label{cor:bounded-preimage}
		For each fixed prime $p$, the bounded preimage problem in
		$\SL(\F_{p^n})$ is $\NP$-complete under polynomial-time
		many-one reductions, for both unary and binary bounds.
	\end{corollary}

	Hardness holds even for $\ell<n$
	(Section~\ref{subsec:diameter}).

	\begin{proof}
		We reduce circuit satisfiability.
		Given a circuit of size $s$, take all free inputs as witnesses
		and apply Theorem~\ref{thm:universality} with
		$n\coloneq c(s+1)^9$, for a sufficiently large even integer $c$.
		This degree accommodates circuits of size $s$ since the
		size bound in the theorem is $n^{1/8-o(1)}$.
		The target has a bounded preimage if and only if the circuit
		is satisfiable.

		For a unary bound, guess the word and verify the instance
		and the product (Section~\ref{subsec:validity}).
		For a binary bound, Dinai's theorem guarantees a
		polynomial-length witness for every yes-instance
		(Section~\ref{subsec:diameter}).
	\end{proof}

	The bijective correspondence in Theorem~\ref{thm:universality}
	also gives completeness results for search and counting.
	A relation $R$ on binary strings is \emph{polynomially balanced}
	if there is a polynomial $b_R$ such that $|y|\le b_R(|x|)$
	whenever $R(x,y)=1$.
	The theorem applies to every polynomially balanced,
	polynomial-time decidable relation, at every admissible degree
	sufficiently large in terms of the input length and the verifier
	(Section~\ref{subsec:relations}).

	\begin{corollary}\label{cor:fnp}
		For each fixed prime $p$, finding a bounded preimage of a
		prescribed target in $\SL(\F_{p^n})$ with a unary length
		bound is $\FNP$-complete under polynomial-time search reductions.
	\end{corollary}

	\begin{corollary}\label{cor:sharp-p}
		For each fixed prime $p$, counting the bounded preimages
		of a prescribed target in $\SL(\F_{p^n})$ with a unary
		bound is $\#\mathrm P$-complete under parsimonious
		polynomial-time reductions.
	\end{corollary}

	The reductions give bijections between the solution sets,
	computable in polynomial time in both directions.
	All three completeness results hold even when the only input
	is the coefficient vector of the varying entry of the target
	(Proposition~\ref{prop:target-only}).
	For any fixed $\varepsilon>0$, we can further restrict the
	input to $n$ and at most $n^\varepsilon$ bits
	(Proposition~\ref{prop:affine-cube}).

	Deciding whether a given nonempty word $u$ is the unique
	shortest nonempty representative of its product is
	$\coNP$-complete (Corollary~\ref{cor:unique-shortest}).
	Hardness persists even when $u$ is known to be shortest.

	\subsection{Related work}
	\label{subsec:related}

	The study of short matrix factorizations is closely connected
	with the Cayley graph hash functions of Tillich and Z\'emor~\cite{Zemor, TZ}.
	Finding a short preimage under these hash functions amounts
	to factoring a prescribed matrix into a short product of
	generators.
	For a particular generating pair of $\SL(\F_p)$,
	Lubotzky~\cite[Prop.~8.1.1, Problem~8.1.2]{Lub94}
	showed that every element is a product of $O(\log p)$
	factors chosen from the generators and their inverses.
	He asked for an algorithm to find such factorizations in
	time polynomial in $\log p$.
	Petit~\cite[Problem~1]{Petit14, PQ13} posed a search version of the bounded preimage problem;
 his aim was to have $\ell$ polynomial in $n$.
In our problem, the bound $\ell$ is part of the input.

	Le Coz et al.~\cite[\S~3.2]{LCBFKK} express matrix
	factorization over finite fields by systems of polynomial
	equations, invoking the general $\NP$-hardness of solving
	such systems as evidence of preimage resistance.
	This does not, however, establish $\NP$-hardness of the
	matrix factorization problem.

	Hardness results for products of matrices are known over
	the integers.
	Blass and Gurevich~\cite[Def.~11.4, Cor.~11.5]{BG95}
	proved $\NP$-completeness of bounded membership in
	$\SL(\mathbb Z)$, allowing a variable set of matrices
	and their inverses.
	Their reduction uses matrices that need not generate the ambient group.
	For the monoid of $2\times2$ matrices of determinant one
	with nonnegative integer entries,
	Cai and Liu~\cite[Abstract]{CL96} proved that bounded
	membership is $\NP$-complete in general but decidable in
	polynomial time for each fixed number of generators.
	For unbounded membership, Bell, Hirvensalo, and
	Potapov~\cite[Thm.~54]{BHP24} proved
	$\NP$-completeness for finitely generated subsemigroups
	of $\mathrm{GL}_2(\mathbb Z)$.
	Ko and Potapov~\cite{KP} studied multiple factorizations
	of a target matrix.

	The representation of the length bound can have a significant
	effect on complexity.
	For permutation groups given by explicit generators, the
	word length problem with a unary bound is
	$\NP$-complete~\manycite{{EG81}{},{LR23}{\S~1.1}}.
	With a binary bound, Jerrum~\cite[Abstract]{Jerrum85}
	proved $\mathrm{PSPACE}$-completeness even for two permutations.
	By contrast, in $\SL(\F_{p^n})$ with fixed $p$, our problem
	is $\NP$-complete for both representations of the bound
	(Corollary~\ref{cor:bounded-preimage}).

	Hardness can also occur when the generating set is fixed
	for each group.
	An example is the $n\times n\times n$ Rubik's Cube, where
	the allowed moves depend only on $n$.
	Demaine, Eisenstat, and Rudoy~\cite[Problem~4, Thm.~5.3]{DER18}
	proved that deciding whether a given configuration can
	be solved in at most $k$ quarter turns of individual slices
	is $\NP$-complete.
	In our construction, for fixed $p$, the field degree
	determines not only the generating pair but also the
	length bound (Proposition~\ref{prop:target-only}).

	For shortest paths in Cayley graphs of groups over prime fields,
	a related result is due to Sardari
	\cite[\S~1.2, Cor.~1.10, Rem.~1.12]{Sardari21}.
	He considered the existence of solutions to
	$x_1^2+\dotsb+x_d^2=N$ in prescribed residue classes
	modulo a given integer.
	For each $d\ge2$, he proved that this problem is
	$\NP$-complete under the generalized Riemann hypothesis
	and Cram\'er's conjecture, or unconditionally under
	randomized reductions.
	He remarks that under the two conjectures this result
	``essentially implies'' that finding a shortest path between
	a generic pair of vertices in a Lubotzky--Phillips--Sarnak
	graph is $\NP$-complete.
	Under Sardari's hypotheses, these are Cayley graphs of
	$\mathrm{PSL}_2(\F_p)$ with symmetric generating sets of
	size $r+1$, where $r$ and $p$ are distinct primes congruent
	to $1$ modulo $4$ and $p$ is a quadratic residue modulo $r$.

	Finally, the bounded preimage problem differs from the
	collision search problem, where the common product of
	two distinct words is not prescribed.
	Under Lubotzky's expansion conjecture, Mullan and Tsaban
	\cite[Thm.~2.3, Conj.~2.4]{MT16} reduced worst-case
	collision search in $\SL(\F_{p^n})$ to the average case
	over the choice of the generating pair, increasing the
	collision length by at most a logarithmic factor.
	Our results concern worst-case complexity and give no
	average-case hardness assertion or security guarantee
	for particular generators.

\subsection{Organization and outline of the proof}
\label{subsec:organization}

In Section~\ref{sec:preliminaries} we formalize the bounded
preimage problem and establish the necessary preliminaries.
The proof of the universality theorem then proceeds in
several stages.
The first step is to encode a Boolean circuit by words in
two affine maps.
The translation part of a product of affine maps is a
weighted sum, with weights determined by the preceding
multipliers.
In Section~\ref{sec:discovery} we explain how this observation
allows us to express the circuit's gate equations through a
polynomial identity.
In Section~\ref{sec:construction} we establish a bijection
between accepting inputs and words in the two affine maps
with a prescribed product.

The matrices representing these maps are upper triangular
and cannot generate the whole special linear group.
To overcome this difficulty, we replace each affine map by
a \emph{block}, a fixed word in two matrices.
The essential step is to show that every sufficiently short
word representing the target splits uniquely into these
blocks (Proposition~\ref{prop:block-forcing}).
We prove this over a rational function field and then
specialize to a finite field without introducing or losing
bounded projective preimages
(Proposition~\ref{prop:specialization}).
The resulting determinant-one matrices generate the whole
group and preserve the required bijection
(Lemma~\ref{lem:fullpair}).

It remains to make the generating pair independent of
the circuit.
In Section~\ref{sec:universality-proof} we achieve this by
encoding the wiring of all circuits up to a given size
on a common layout (Appendix~\ref{app:grid}).
This allows us to fix the field, the generators and the
length bound in advance, so that only one entry of the
target matrix depends on the individual circuit and its data.

In Section~\ref{sec:complexity-consequences} we derive the
consequences for decision, search, counting and uniqueness.
We conclude in Section~\ref{sec:future} with further
observations and open problems.
The more technical parts of the proofs are deferred to
the appendices.

	\section{The bounded preimage problem}
	\label{sec:preliminaries}

	Fix a prime $p$.
	We formalize the bounded preimage problem introduced in
	Section~\ref{subsec:motivation} as follows.

	\medskip
	\noindent\textbf{Problem:} \Preimage{}.

	\begin{description}
		\item[Input.]
		A monic irreducible polynomial $f\in\F_p[X]$ of degree $n$,
		an ordered generating pair $(A_0,A_1)$ of
		$G\coloneq\SL(K)$, where $K\coloneq\F_p[X]/(f)$,
		a target $C\in G$, and a positive integer $\ell$.

		\item[Question.]
		Is there a nonempty binary word $w=b_1\dotsm b_k$ such that
		\[
		1\le k\le\ell
		\qquad\text{and}\qquad
		A_{b_1}\dotsm A_{b_k}=C?
		\]
	\end{description}

	The field degree $n$ varies.
	Unless otherwise stated, $\ell$ is given in unary.
	In the search version, we ask for such a word if one exists;
	in the counting version, we ask for the number of such words.
	Invalid inputs are rejected and have no solutions.

	\subsection{The length bound}
	\label{subsec:diameter}

	Let $S\coloneq\{A_0,A_1\}$.
	The directed Cayley graph of $G$ with respect to $S$ has,
	for each $g\in G$ and each $b\in\bits$, an edge from $g$
	to $gA_b$ labeled $b$.
	Its directed diameter $\operatorname{diam}^+(G,S)$ is the
	maximum, over all elements of $G$, of the length of a
	shortest representative, allowing the empty word for $I$.

	For words allowing inverses, Helfgott~\cite[Main Theorem]{Helfgott}
	proved a polylogarithmic diameter bound for $\SL(\F_p)$.
	For extensions to groups of bounded rank, see Breuillard,
	Green, and Tao~\cite{BGT} and Pyber and Szab\'o~\cite{PS}.
	Here we need a bound for positive words.

	By Dinai's theorem~\cite[Cor.~1.2]{Dinai}, there are positive
	absolute constants $c$ and $d$ such that
	\[
	\operatorname{diam}^+(G,S)\le c(\log |G|)^d
	\]
	for every finite field $K$ and every generating set $S$
	of $\SL(K)$.
	Since $|G|=p^n(p^{2n}-1)$, we have
	$\operatorname{diam}^+(G,S)=O_p(n^d)$.
	To obtain a nonempty representative of $C$, prefix a
	shortest representative of $A_0^{-1}C$ by the letter $0$.
	This gives a length bound of
	$\operatorname{diam}^+(G,S)+1$, also for $C=I$.

	Fix a polynomial $L_p$ with integer coefficients such that
	\[
	L_p(n)\ge\max\{n,\operatorname{diam}^+(G,S)+1\}
	\]
	for all $n$ and all generating pairs.
	Every valid instance with $\ell\ge L_p(n)$ has a solution.
	Consequently, even when $\ell$ is given in binary, every
	yes-instance has a witness of length at most
	$\min\{\ell,L_p(n)\}$.

	In the reduction proving Corollary~\ref{cor:bounded-preimage},
	we have $\ell<n$ by the choice of degree in
	Section~\ref{subsec:common-pair}.
	Even including the empty word, there are
	$2^{\ell+1}-1<2^n$ words of length at most $\ell$,
	whereas $|G|\ge2^n(4^n-1)$.
	Thus the proportion of elements of $G$ with a bounded
	preimage is less than $1/(4^n-1)$, and
	$\ell<\operatorname{diam}^+(G,S)$.

	\subsection{The input representation and its verification}
	\label{subsec:validity}

	We represent each element of $\F_p[X]/(f)$ by its $n$
	coefficients in the ordered basis $1,X,\dotsc,X^{n-1}$
	modulo $f$.
	For fixed $p$, field operations and multiplication of
	two-by-two matrices take time polynomial in $n$.

	To verify an instance, we check the input format, the
	monicity of $f$, and the determinants of the matrices
	directly.
	We check irreducibility by Rabin's test
	\cite[MIT report, Lem.~1]{Rabin}.
	It remains to verify that $A_0$ and $A_1$ generate $\SL(K)$.

	For $n\le2$ we can enumerate the generated group,
	since $p$ is fixed.
	Assume that $n>2$.
	By Dickson's classification
	\manycite{{GZ}{Thm.~A.1},{Giudici}{Thms.~2.1, 2.2}},
	every maximal subgroup of $\mathrm{PSL}_2(K)$ in these
	degrees is a point stabilizer, a dihedral group, or a
	subfield subgroup.
	Thus the generation criterion of McCullough and Wanderley
	\cite[\S~11(1)--(5)]{MW} reduces to the following three
	tests on the traces $\alpha$, $\beta$, and $\gamma$ of
	$A_0$, $A_1$, and $A_0A_1$, respectively.
	\begin{enumerate}
		\item At most one trace vanishes.
		\item $\alpha^2+\beta^2+\gamma^2-\alpha\beta\gamma\ne4$.
		\item $\F_p(\alpha^2,\beta^2,\gamma^2,\alpha\beta\gamma)=K$.
	\end{enumerate}
	For the last test, check for each prime divisor $q$ of $n$
	that the map $z\mapsto z^{p^{n/q}}$ moves at least one of
	the four field elements.
	All these tests take polynomial time in $n$.
	The validity of an instance and the product of a given
	word can thus be verified in polynomial time.
	Together with the witness length bound in
	Section~\ref{subsec:diameter}, this gives membership
	in $\NP$ even for binary length bounds.

	\section{From circuits to words}
	\label{sec:discovery}

	Given a Boolean circuit $\mathcal C$ with $j$ free input bits,
	including the unused ones, our goal is to construct a
	bijection, computable in polynomial time in both directions,
	\begin{equation}\label{eq:goal-bijection}
		\{a\in\bits^j:\mathcal C(a)=1\}
		\longleftrightarrow
		\{w\in\bits^+:|w|\le\ell,\ h(w)=C\}.
	\end{equation}
	Thus each accepting input must give exactly one bounded
	preimage, and every bounded preimage must arise in this way.
	The circuit description lists every input, and we identify
	malformed descriptions with a fixed rejecting circuit.

	For now, the field, the generating pair, and the length
	bound may depend on the circuit.
	In Section~\ref{subsec:common-pair} we fix all three in advance.
	We begin with affine maps, whose products provide a convenient
	way to encode polynomial identities.
	Later, when passing to generators of the whole special
	linear group, we must ensure that no additional words
	represent the target.

	\subsection{The translation of a word}
	\label{subsec:weighted-sum}

	We write $[u,v]$ for the affine map $y\mapsto uy+v$, where
	$u\ne0$, and call $u$ its multiplier and $v$ its translation.
	Composition gives
	\[
	[u,v][u',v']=[uu',v+uv'].
	\]
	Thus in a product of affine maps, each translation is
	weighted by the product of the preceding multipliers.

	For a positive word in the letters $[u_0,v_0]$ and
	$[u_1,v_1]$, let $S_i(u_0,u_1)$ be the sum, over the
	occurrences of letter $i$, of the products of the
	preceding multipliers.
	The product of the word is
	\begin{equation}\label{eq:weighted-sum}
		[u_0^{a_0}u_1^{a_1},
		v_0S_0(u_0,u_1)+v_1S_1(u_0,u_1)],
	\end{equation}
	where $a_0$ and $a_1$ are the letter counts.
	This formula is also obtained from the Magnus embedding
	and Fox derivatives by specializing the generators of
	the free abelian group to $u_0,u_1$ and the two module
	generators to $v_0,v_1$, respectively
	\manycite{{Magnus}{},{Sale}{\S~3.1},{Fox}{eqs.~(2.7), (2.8)}}.
	We use the same formula in Appendix~\ref{app:forcing-coarse}.

	Let $Z$ be an indeterminate and $x$ a nonzero rational
	function of $Z$ over $\F_p$.
	Take the letters
	\begin{equation}\label{eq:letters}
		\begin{aligned}
			L_0&\coloneq[x,0],\\
			L_1&\coloneq[Z/x,1].
		\end{aligned}
	\end{equation}
	Only occurrences of $L_1$ contribute to the translation.
	Number them from zero.
	If $i_j$ copies of $L_0$ precede occurrence $j$ of $L_1$,
	the preceding multipliers have product
	\[
	x^{i_j}(Z/x)^j=Z^jx^{i_j-j}.
	\]
	Its contribution to the translation is therefore
	$Z^jx^{t_j}$, where $t_j\coloneq i_j-j$.

	The order of the letters thus determines the exponents
	$t_j$, which we shall use to encode the circuit.

	\subsection{Three choices per block}
	\label{subsec:three-choices}

	A first attempt is to encode a bit by choosing between
	the two blocks $L_1L_0$ and $L_0L_1$.
	Both have multiplier $Z$, but their translations are
	$1$ and $x$, respectively.
	The translations of two strings of such blocks of the
	same length differ by
	$(x-1)\sum_j(e_j-e'_j)Z^j$, where $e_j,e'_j$ are zero
	for $L_1L_0$ and one for $L_0L_1$.

	For $x\ne1$ the product determines the string, and for
	$x=1$ it is independent of the string.
	This is too restrictive: neither case allows a prescribed
	product with exactly three representing strings of blocks,
	as required for the two-input NAND circuit.

	We therefore seek blocks that encode the three digits
	$0,1,2$ as exponents.
	We cannot simply take $i_j=j+\alpha_j$ for digits
	$\alpha_j\in\{0,1,2\}$, since a digit $2$ followed by
	$0$ would decrease the prefix count.
	Instead, take
	\begin{equation}\label{eq:blocks}
		K(\alpha)\coloneq
		L_0^\alpha L_1L_0^{2-\alpha}L_1=[Z^2,x^\alpha+Zx]
	\end{equation}
	for $\alpha\in\{0,1,2\}$.

	Each block contains two copies of each letter.
	The first occurrence of $L_1$ encodes the digit $\alpha$,
	while the second restores the balance for the next block.
	For a positive integer $m_*$ and a string
	$(\alpha_j)_{j<m_*}$ of these digits, the prefix counts
	in the product of the blocks $K(\alpha_j)$ satisfy
	\begin{equation}\label{eq:prefix-counts}
		\begin{aligned}
			i_{2j}&=2j+\alpha_j,&t_{2j}&=\alpha_j,\\
			i_{2j+1}&=2j+2,&t_{2j+1}&=1.
		\end{aligned}
	\end{equation}
	In particular, the prefix counts are nondecreasing for
	every choice of the ternary digits.

	Let $R$ be a nonzero rational function in an indeterminate
	$S$ over $\F_p$ and take $x\coloneq R(Z^2)$.
	The contributions of the even and odd occurrences of $L_1$
	lie in $\F_p(Z^2)$ and $Z\F_p(Z^2)$, respectively.
	Since $1,Z$ form a basis of $\F_p(Z)$ over $\F_p(Z^2)$,
	we can recover their sums separately.
	The odd occurrences make a fixed contribution, whereas
	the even occurrences encode the chosen digits.

	\subsection{Disjoint supports}
	\label{subsec:identity}

	We now express the ternary digits in terms of two
	polynomials with binary coefficients.

	Let $J_k\coloneq\sum_{j<k}S^j$.
	For a polynomial $A=\sum_i A_iS^i$, let
	$\supp A\coloneq\{i:A_i\ne0\}$.
	Call $A$ \emph{binary} if each $A_i$ is a bit.
	Before the substitution $S=Z^2$, the even occurrences
	contribute the sum $\sum_{j<m_*}S^jR^{\alpha_j}$.

	Define
	\begin{equation}\label{eq:ternary-table}
		\begin{aligned}
			A&\coloneq\sum_{\alpha_j=0}S^j,\\
			B&\coloneq\sum_{\alpha_j=2}S^j.
		\end{aligned}
	\end{equation}
	Thus the digit $\alpha_j$ determines the pair of
	coefficients $(A_j,B_j)$ as follows:
	\[
	\begin{array}{c|ccc}
		\alpha_j&0&1&2\\ \hline
		(A_j,B_j)&(1,0)&(0,0)&(0,1).
	\end{array}
	\]
	The ternary strings correspond bijectively to pairs of
	binary polynomials of degree less than $m_*$ with disjoint
	supports.

	Since $J_{m_*}-A-B$ indicates the positions with digit one,
	we have
	\begin{equation}\label{eq:collapse}
		\begin{aligned}
			\sum_{j<m_*}S^jR^{\alpha_j}
			&=A+R(J_{m_*}-A-B)+R^2B\\
			&=RJ_{m_*}+(1-R)(A-RB).
		\end{aligned}
	\end{equation}
	For $R\ne1$, prescribing the product of the affine blocks
	is therefore equivalent to prescribing the value of
	$A-RB$.
	More explicitly, we choose polynomials $X$ and $Y$
	and require
	\begin{equation}\label{eq:ARBU}
		A-RB=X-RY.
	\end{equation}

	\begin{example}\label{ex:collision}
		For $R\coloneq1+S$ over $\F_2$, the strings $(2,0)$
		and $(0,1)$ give the pairs $(S,1)$ and $(1,0)$,
		respectively.
		Both have $A-RB=1$.
		Thus $K(2)K(0)=K(0)K(1)$, although the product is
		not constant on strings of length two.
	\end{example}

	\subsection{One unknown polynomial}
	\label{subsec:one-unknown}
	\label{sec:poly}

	We next reduce the problem of finding two polynomials
	$A$ and $B$ to that of finding a single polynomial whose
	coefficients will encode the circuit variables.

	Take coprime polynomials $F,G\in\F_p[S]$ of the same
	positive degree $D$, let $0<w<D$, and let
	$m_*\coloneq D+w$.
	We use equal degrees so that $R\coloneq F/G$ has neither
	a zero nor a pole at infinity.
	In~\eqref{eq:ARBU} choose $X,Y\in\F_p[S]$ of degree
	less than $m_*$.
	The pair $(X,Y)$ is a particular solution of the identity,
	but need not consist of binary polynomials with disjoint
	supports.
	We therefore need no accepting input to construct it.

	By coprimality, the solutions of $G(A-X)=F(B-Y)$
	with $\deg A,\deg B<m_*$ are precisely
	\begin{equation}\label{eq:pq}
		\begin{aligned}
			A&=X+FW,\\
			B&=Y+GW,
		\end{aligned}
	\end{equation}
	where $\deg W<w$, with $\deg0\coloneq-\infty$.
	Either polynomial determines $W$ by division.

	Our task is now to choose $F,G,X,Y$ so that the requirement
	that $A$ and $B$ be binary with disjoint supports imposes
	the gate equations on the coefficients of
	$W=\sum_{i<w}W_iS^i$.

	\subsection{The gate equations}
	\label{sec:gate}
	\label{subsec:coefficient-tests}

	Take one bit for each input and each gate output,
	prescribe the constants, impose the gate relations,
	and require the circuit output to be one.
	We call these conditions the \emph{gate equations}.
	Since the circuit is acyclic, each accepting input
	extends uniquely to a solution of the gate equations.
	Conversely, every solution determines an accepting
	input by restriction.

	Let $R_1$ be the relation requiring exactly one of
	three bits to be one.
	By Schaefer's lemma~\cite[Lem.~3.5]{Schaefer78}, every
	Boolean relation can be expressed by $R_1$ conditions
	and prescribed bits, using auxiliary bits.
	Since we require a bijection, rather than merely
	preservation of satisfiability, it is important that
	these auxiliary bits be uniquely determined.
	By the theorem of Lagerkvist and Nordh~\cite[Thm.~13]{LN19},
	we may require a unique extension of each satisfying
	assignment, allowing also equalities.
	For example, three $R_1$ conditions suffice for
	$z=\neg(x\lor y)$~\cite[Lem.~28]{GHT24}.

	Introduce complements by $x+\bar x=1$ and express
	equality by $y+\bar x=1$.
	Give constants their own prescribed bits.
	For each occurrence of $x$ in an $R_1$ condition use
	a fresh copy $y$ with $y+\bar x=1$.
	Since our relations have bounded arity, the number of
	bits and equations is linear in the circuit size,
	and the auxiliary bits are computable by fixed truth tables.

	\emph{Odd characteristic.}
	For bits $x,y,z$, the relation $R_1(x,y,z)$ amounts to
	$x+y+z=1$ in $\F_p$.
	To impose a sum $v=c$, we use
	\begin{equation}\label{eq:bit-test}
		\{v-c,c-v\}\subseteq\bits\iff v=c.
	\end{equation}
	Indeed, in odd characteristic the only field element
	such that both it and its negative are bits is zero.
	The two signs will occur in the copies in~\eqref{eq:odd-Y}.

	\emph{Characteristic two.}
	Here $x+y+z=1$ admits one additional triple,
	$(1,1,1)$, which we exclude by imposing $xy=0$.
	Thus the gate equations reduce to affine equations
	and conditions requiring that two specified bits
	cannot both be one.

	Pair each variable with zero and add one pair for each
	such product, using affine equations to prescribe its
	entries.
	For $w_*$ pairs take $w\coloneq2w_*$ and store the two
	entries of pair $i$ at positions $i$ and $i+w_*$ of $W$.
	The product conditions are precisely
	\begin{equation}\label{eq:pairs-at-once}
		W_iW_{i+w_*}=0
	\end{equation}
	for all $i<w_*$, or equivalently,
	$\supp W\cap\supp(S^{w_*}W)=\varnothing$.

	Affine equations can also be tested by disjointness.
	To impose $\sum_{i\in I}W_i=c$, test disjointness of
	$S^d$ and $cS^d+\sum_{i\in I}S^{d-i}W$ for $d\ge w-1$.
	The only coefficient that matters is the one at position
	$d$, namely $c+\sum_{i\in I}W_i$.

	\begin{example}[A two-input NAND circuit]\label{ex:nand}
		In characteristic two we can use two pairs directly
		to express the AND gate $g=uv$.
		The pair $(1+u,g)$ requires $g=0$ when $u=0$,
		while the pair $(u,v+g)$ requires $g=v$ when $u=1$.
		Together these conditions are equivalent to $g=uv$.
		We require the NAND output $1+g$ to be one.

		Pairing the four variables with zero and adding the two
		pairs for the AND gate gives $w_*=6$ and $w=12$.
		The six columns of the following table are the required
		pairs.
		\[
		\begin{array}{c|rrrrrr}
			i&0&1&2&3&4&5\\ \hline
			W_i&u&v&g&1+g&1+u&u\\
			W_{i+6}&0&0&0&0&g&v+g
		\end{array}
		\]
		We have the ten affine equations
		$W_6=W_7=W_8=W_9=0$,
		$W_0+W_4=1$, $W_2+W_{10}=0$, $W_0+W_5=0$,
		$W_1+W_2+W_{11}=0$, $W_2+W_3=1$, and $W_3=1$.

		Each of the accepting inputs $00$, $01$, and $10$
		gives a unique solution.
		The corresponding polynomials $W$ are
		\[
		S^3+S^4,\qquad
		S+S^3+S^4+S^{11},\qquad
		1+S^3+S^5,
		\]
		respectively.
		For the input $11$, the value $g=1$ contradicts $W_3=1$,
		and the value $g=0$ violates the condition for $i=5$
		in~\eqref{eq:pairs-at-once}.
	\end{example}

	\subsection{What remains to be proved}
	\label{subsec:construction-requirements}

	The preceding discussion reduces the encoding of a circuit
	to tests on the coefficients of a single polynomial $W$.
	We must now realize these tests simultaneously through
	the requirement that the polynomials $A$ and $B$
	in~\eqref{eq:pq} be binary with disjoint supports.

	In characteristic two we can replace $A$ by
	$J_{m_*}+A+B$ in the disjointness test, since the two
	polynomials agree on $\supp B$.
	For a single circuit in odd characteristic we separate
	the positions of the variables by a Sidon
	construction~\cite[eq.~(1)]{ET41}.

	To establish the bijection~\eqref{eq:goal-bijection},
	we must also ensure that no additional words attain
	the target.
	There are three steps to this argument.
	\begin{enumerate}
		\item For our choice of $R$, $X$, and $Y$, every integer
		solution of
		\[
		\sum_{j<m_*}S^jR^{t_j}
		=RJ_{m_*}+(1-R)(X-RY)
		\]
		must have $t_j\in\{0,1,2\}$ for every $j$.
		\item The odd occurrences of $L_1$ must have exponent one
		in every affine word attaining the target.
		Together with the first condition, this forces the
		four-letter block structure.
		\item Finally, every bounded word in the two matrix
		generators attaining the target must split uniquely into
		the blocks representing the affine letters.
	\end{enumerate}
	These are the requirements of the construction in
	Section~\ref{sec:construction}.

	\section{The mathematical construction}
	\label{sec:construction}

	Fix a prime $p$.
	The construction has three stages: from gate equations
	to disjoint polynomial pairs, from these pairs to affine
	words, and from affine words to matrix words.
	Each stage must preserve the entire solution set.

	All parameters are constructed from the circuit, without
	knowing an accepting input.
	The constructions and both directions of the bijections are
	deterministic and take polynomial time.
	We use the variable $S$ for the polynomial data and substitute
	$S=Z^2$ in~\eqref{eq:dilate}.

	\subsection{Stage I. Polynomial encoding}
	\label{sec:stage-poly}

	We choose $F$, $G$, $X$, and $Y$ so that the binary
	coefficients and disjoint supports of the polynomials
	in~\eqref{eq:pq} impose exactly the gate equations of
	Section~\ref{sec:gate}.
	For a related use of disjoint supports of shifted configurations,
	see Ushakov and Weiers~\cite[Prop.~3.1]{UW}.

	The normal forms in Appendix~\ref{app:polynomial-forms}
	serve three further purposes, preparing for the inverse
	maps in Stages~II and~III.
	Repeated blocks or opposite signs restrict the exponents and
	prevent cancellation in signed sums
	(Appendix~\ref{app:exponent-arguments} and
	Lemma~\ref{lem:signed-sum}).
	The endpoint coefficients and an isolated coefficient allow
	us to locate the letters in the final matrix words
	(Lemmas~\ref{lem:reciprocal-gap} and~\ref{lem:end-value}).
	For odd $p$, we arrange that $-F/G$ is a square, so that
	we can normalize the first matrix generator to determinant
	one after specialization in a field containing a square
	root of $-1$.

	\begin{lemma}\label{lem:param}
		For the gate equations of Section~\ref{sec:gate}, we can construct coprime polynomials $F$ and $G$ in $\F_p[S]$ of the same positive degree $D$, an integer $0<w<D$, and polynomials $X$ and $Y$ of degree less than $m_*\coloneq D+w$.
		The polynomials have the normal forms of Appendix~\ref{app:polynomial-forms}.

		Let $R\coloneq F/G$.
		The solutions of the system are in bijection with the pairs of binary polynomials $A$ and $B$ of degree less than $m_*$ with disjoint supports and $A-RB=X-RY$.
		The construction and the bijection in both directions take polynomial time.
	\end{lemma}

	We prove Lemma~\ref{lem:param} in Appendix~\ref{app:structured-proof}.

	\subsection{Stage II. From arithmetic to words}
	\label{sec:stage-aff}

	\subsubsection{The integer exponent identity}
	\label{sec:exp}

	By~\eqref{eq:collapse}, prescribing $A-RB$ amounts to
	prescribing a sum of powers of a rational function.
	In an arbitrary affine word the exponents $t_j$ need not
	belong to $\{0,1,2\}$.
	The next lemma shows that the prescribed sum itself forces
	this restriction.

	Derksen and Masser~\cite{DM} study related equations over
	multiplicative groups in positive characteristic.
	Here the group is cyclic and the number of terms varies
	with the circuit.

	\begin{lemma}\label{lem:exponents}
		Assume the normal form of Lemma~\ref{lem:param} for the polynomials $F$, $G$, $X$, and $Y$.
		Let $R\coloneq F/G$ and $T_0\coloneq RJ_{m_*}+(1-R)(X-RY)$.
		Every integer solution of
		\begin{equation}\label{eq:identity}
			\sum_{j=0}^{m_*-1}S^jR^{t_j}=T_0
		\end{equation}
		belongs to $\{0,1,2\}^{m_*}$.
		Taking the indicator polynomials of the positions with exponents zero and two, respectively, gives a bijection with the pairs of Lemma~\ref{lem:param}.
		The bijection is computable in polynomial time in both directions.
	\end{lemma}

	For exponents in $\{0,1,2\}$, the assertion follows
	from~\eqref{eq:collapse}, since $R\ne1$.
	To exclude the remaining exponents, we use a fact that
	will also be useful in Stage~III: terms separated by a
	sufficiently large gap in their exponents must cancel
	separately on either side of the gap.

	\begin{lemma}\label{lem:power-separation}
		Let $U,V\in\F_p[S]$ be nonzero and coprime, $r\coloneq U/V$, and $d\coloneq\max\{\deg U,\deg V\}$.
		The kernel of substitution $y=r$ in $\F_p[S,y]$ is $(Vy-U)$.
		Every nonzero element of this ideal has $S$-degree at least $d$.

		Suppose that $\sum_j c_j(S)r^{e_j}=0$ for polynomials $c_j$ of degree at most $B$ and integers $e_j$ with minimum $a$ and maximum $b$.
		Then
		\[
		\begin{aligned}
			U&\mid\sum_{e_j=a}c_j,\\
			V&\mid\sum_{e_j=b}c_j.
		\end{aligned}
		\]
		If two consecutive distinct exponents differ by $g$ with $gd>B$, the sums on either side of the gap vanish separately.
		This last assertion holds also for rational coefficients $c_j$ whose pole orders at each point $P$, including infinity, are bounded by $B_P\ge0$, where $\sum_P B_P=B$.
		We count points over the algebraic closure.
	\end{lemma}
	\begin{proof}
		By the factor theorem and Gauss's lemma~\cite[Cor.~2.6.4(i)]{CL}, the kernel is generated by the primitive polynomial $Vy-U$.
		Degrees in $S$ add, giving the lower bound.
		After division by $r^a$, clear denominators and reduce modulo $U$ and $V$, respectively, to obtain the two divisibilities.

		For the gap, compare Lenstra's result over number fields~\cite[Prop.~2.3]{Lenstra}.
		For a gap from $i$ to $i+g$, let
		\[
		A\coloneq\sum_{e_j\le i}c_jr^{e_j-i}=-\sum_{e_j\ge i+g}c_jr^{e_j-i}.
		\]
		The second expression at the zeros of $r$ and the first elsewhere give
		\[
		\operatorname{ord}_P A\ge g\max\{0,\operatorname{ord}_P r\}-B_P.
		\]
		These bounds sum to $gd-B>0$, so $A=0$ by the degree formula for principal divisors~\cite[Thm.~1.4.11]{Sticht}.
	\end{proof}

	We use the same degree formula for interpolation: a nonzero
	rational function cannot have more zeros than poles, counted
	with multiplicities.
	In a sum of Laurent monomials in rational functions $r_i$,
	let $w_i$ be the width of the range of exponents of $r_i$,
	including zero, and let $\deg r_i$ be the maximum of the
	degrees of its numerator and denominator in lowest terms.
	The pole orders have common bounds of total at most $\sum_i w_i\deg r_i$, since an exponent interval $[a,b]$ contributes at most $-a$ times the orders of the zeros and $b$ times the orders of the poles.
	Thus a sum vanishing at more than $\sum_i w_i\deg r_i$ points is zero.

	In Appendix~\ref{app:exponents} we apply this lemma to the indicators of the extreme exponents in~\eqref{eq:identity}.
	The opposite signs for odd $p$ and the first eight blocks for $p=2$ exclude all exponents outside $\{0,1,2\}$.

	\subsubsection{Realizing the identity by affine words}
	\label{sec:aff}

	Jaax and Kiefer~\cite[Cor.~14]{JK} proved that membership in monoids of nonconstant integer affine maps is $\NP$-complete.
	We use two maps over a rational function field, with prescribed multiplier and translation.

	Recall the affine letters~\eqref{eq:letters}.
	In the blocks~\eqref{eq:blocks}, the even-indexed occurrences
	of $L_1$ encode the ternary digits, while each odd-indexed
	occurrence has exponent one
	(by~\eqref{eq:prefix-counts}).
	Substituting $S=Z^2$ allows us to separate their contributions
	to the translation.
	Including both contributions, let
	\begin{equation}\label{eq:dilate}
		\begin{aligned}
			m&\coloneq 2m_*,\\
			x&\coloneq R(Z^2),\\
			T&\coloneq T_0(Z^2)+ZxJ_{m_*}(Z^2).
		\end{aligned}
	\end{equation}
	By Appendix~\ref{app:structured-proof}, we have $D>100w$
	in both characteristics, and thus $m>100$.

	\begin{lemma}\label{lem:interleaved}
		For the data of Lemma~\ref{lem:param}, the integer solutions of~\eqref{eq:identity} are in bijection with the positive words in $L_0$ and $L_1$ with product $[Z^m,T]$.
		Every such word contains exactly $m$ copies of each letter.
		The bijection is computable in polynomial time in both directions.
	\end{lemma}

	\begin{proof}
		Take a word with product $[Z^m,T]$.
		If it contains $a_0$ and $a_1$ copies of the two letters,
		its multiplier is $Z^{a_1}x^{a_0-a_1}$.
		The order at zero of the multiplier counts the copies of
		$L_1$, since $x(0)\ne0$.
		Thus $L_1$ occurs $m$ times, and $L_0$ also occurs $m$
		times since $x$ is nonconstant.
		Let $i_j$ count the copies of $L_0$ preceding occurrence $j$ of $L_1$, starting at zero, and let $t_j\coloneq i_j-j$.
		By~\eqref{eq:weighted-sum}, we have $\sum_{j<m} Z^j x^{t_j}=T$.
		Taking the even part in the basis $1,Z$ over $\F_p(Z^2)$, we obtain~\eqref{eq:identity} for the tuple $(t_{2j})_{j<m_*}$, with $S=Z^2$.
		By Lemma~\ref{lem:exponents}, these exponents belong to $\{0,1,2\}$.

		Conversely, for a solution $(\alpha_j)_{j<m_*}$, the product of the blocks $K(\alpha_j)$ of~\eqref{eq:blocks} has the required multiplier and translation by~\eqref{eq:dilate}.
		Its odd-indexed exponents are one by~\eqref{eq:prefix-counts}.

		It remains to rule out other ways of interleaving the letters
		while preserving the same even-indexed exponents.
		In Appendix~\ref{app:interleaving} we show that every word
		attaining the target has $t_{2j+1}=1$ for all $j<m_*$.
		Since the prefix counts determine the word, the two
		polynomial-time maps are inverses.
	\end{proof}

	\subsection{Stage III. From affine words to matrix words}
	\label{sec:mat}

	We now have the required bijection for affine words,
	but their upper triangular matrices cannot generate the
	whole special linear group.
	Identify $y$ with the point of the projective line
	represented by $(y,1)^{\mathsf T}$.
	We use the substitution
	\[
	\begin{aligned}
		L_0&\longmapsto P,\\
		L_1&\longmapsto QPQ^N,
	\end{aligned}
	\]
	where $P$ is diagonal and $Q$ moves $\infty$, but the
	long block $QPQ^N$ fixes $\infty$.
	Thus the blocks act as affine maps even though the
	individual letters need not do so.
	Prescribing the trace $t$, determinant one, and lower left
	entry one of $Q$ leaves one free entry $a$.
	The condition that $QPQ^N$ fix $\infty$ is linear in $a$.

	Let $N$ be the least power of $p$ greater than $5m^3$,
	and let $\ell\coloneq(N+3)m$.
	This is the length of a word containing $m$ blocks of
	each kind.
	Choosing a power of $p$ simplifies the computation
	of $Q^N$ by Frobenius.
	The inequality $N>5m^3$ is used in the degree estimate
	in Appendix~\ref{app:forcing-coarse}, where we use residues
	modulo $N+1$ and telescope the diagonal changes of basis.

	\subsubsection{Realizing the two blocks}
	\label{subsec:realizing-blocks}

	Let $t$ be an indeterminate.
	We work over $\F_p(t)$, identifying matrices that differ
	by a nonzero scalar until the final specialization.
	For a matrix $Q$ of trace $t$ and determinant one,
	write $Q^N=cQ+dI$.
	By Mc~Laughlin's formula~\cite[Thm.~1, eqs.~(7)--(8)]{McL},
	with determinant one and coefficients reduced modulo $p$,
	the polynomials $c$ and $-d$ are $y_{N-1}$ and $y_{N-2}$
	in his notation.
	They are monic of degrees $N-1$ and $N-2$, respectively,
	and each contains only powers of the parity of its degree.
	For the distinct eigenvalues $\lambda,\lambda^{-1}$ of $Q$ we have $c=(\lambda^N-\lambda^{-N})/(\lambda-\lambda^{-1})=(\lambda-\lambda^{-1})^{N-1}$ by Frobenius.
	Let
	\begin{equation}\label{eq:Zc}
		Z\coloneq c^2=(t^2-4)^{N-1}.
	\end{equation}
	For $p=2$ and $N=2^h$, repeated squaring of $Q^2=tQ+I$ gives $c=t^{N-1}$ and $d=\sum_{i=1}^{h}t^{N-2^i}$.
	Since $c^2$ is nonconstant, the substitution $Z=c^2$ embeds $\F_p(Z)$ into $\F_p(t)$.
	In~\eqref{eq:dilate} we thus have $S=c^4$ and $x=F(c^4)/G(c^4)$.

	Let
	\begin{equation}\label{eq:physical}
		\begin{aligned}
			a&\coloneq-\frac{xd+ct}{c(x-1)},\\
			w_0&\coloneq a(t-a)-1,\\
			P&\coloneq\begin{pmatrix}x&0\\0&1\end{pmatrix},\\
			Q&\coloneq\begin{pmatrix}a&w_0\\1&t-a\end{pmatrix}.
		\end{aligned}
	\end{equation}
	We chose $a$ to make the lower left entry $x(ca+d)+c(t-a)$ of $B\coloneq QPQ^N$ vanish.
	Indeed,
	\[
	B=\begin{pmatrix}-c&w_0(1-x)d\\0&-x/c\end{pmatrix}.
	\]
	Thus the block $B$ acts by $[Z/x,z_0]$, where $z_0\coloneq w_0c(x-1)d/x$.
	If $w_0=0$, then $t=a+1/a$, giving a rational right inverse for a map of degree two.
	Thus $w_0\ne0$ and $z_0\ne0$.

	The two blocks therefore act as the original affine letters,
	with their translations rescaled by the same nonzero factor
	$z_0$, preserving all identities between affine words.
	The target becomes $[Z^m,z_0T]$.
	A product of $m$ blocks of each kind uses $2m$ copies of $P$
	and $(N+1)m$ copies of $Q$.

	\subsubsection{Forcing the block structure}
	\label{subsec:forcing-blocks}

	Expanding an affine word into blocks gives a matrix word
	attaining the target.
	The main difficulty is the converse: every word attaining
	the target within the length bound must admit exactly
	such a decomposition.

	\begin{proposition}[Block forcing]
		\label{prop:block-forcing}
		For the data of Lemma~\ref{lem:param} and~\eqref{eq:dilate}, let $P$ and $Q$ be as in~\eqref{eq:physical}.
		Over $\F_p(t)$, every word of length at most $\ell$ in $P$ and $Q$ attaining the projective target $[Z^m,z_0T]$ splits uniquely into the blocks $P$ and $QPQ^N$, with $m$ blocks of each kind.
	\end{proposition}

	Fix such a word.
	Let $a_P$ and $a_Q$ be the numbers of occurrences of $P$
	and $Q$, respectively.
	Number the occurrences of $P$ from zero and let the
	position $k_j$ of occurrence $j$ be the number of copies
	of $Q$ preceding it.
	The counts and these positions determine the word.

	We proceed in four steps.
	First we prove that $a_P=2m$ and $a_Q=(N+1)m$.
	We then locate the $k_j$, first approximately and then
	exactly: each is of the form $(N+1)r$ for $0\le r\le m$
	or $(N+1)r+1$ for $0\le r<m$.
	The former are the boundaries of successive groups of
	$N+1$ copies of $Q$, including the ends of the word.
	Finally, we prove that each position of the latter kind
	contains exactly one copy of $P$, the interior letter
	of a long block.

	\paragraph{Step 1. The letter counts.}
	We first obtain approximate counts from the action on a
	tree, and then make them exact by specializing to values
	at which the product becomes triangular.
	Work in an eigenbasis of $Q$ with eigenvalues $\lambda$
	and $\lambda^{-1}$.
	Let $\tau\coloneq\lambda^2$, $\nu\coloneq\tau^N$, and $H_z\coloneq\operatorname{diag}(z,1)$.
	Projectively, we have $Q=H_\tau$ and $Q^N=H_\nu$.
	By the formula for $c$,
	\begin{equation}\label{eq:block-Z}
		Z=\frac{(\nu-1)^2\tau}{\nu(\tau-1)^2}.
	\end{equation}
	In the basis of~\eqref{eq:independent}, the representative of $P$ has determinant $x$ and entries bounded at $\tau=\infty$.
	Since $F$ and $G$ have equal degree, the function $x$ is a unit there.

	For the triangular specializations of $Q$, let
	\begin{equation}\label{eq:sv}
		\begin{aligned}
			\psi(Z)&\coloneq\frac{x(Z-x)}{Z(x-1)},\\
			v(Z)&\coloneq\frac{x(x-1)}{Z-x}.
		\end{aligned}
	\end{equation}
	Then $\psi v=x^2/Z$.

	\begin{lemma}\label{lem:block-counts}
		Every word of length at most $\ell$ attaining the projective target has $a_P=2m$ and $a_Q=(N+1)m$.
	\end{lemma}

	\begin{proof}
		In the Bruhat--Tits tree of $\F_p(\lambda)$ at infinity, $P$ fixes the standard vertex since its entries are bounded and its determinant is a unit.
		The matrix $Q=H_{\lambda^2}$ moves this vertex by two edges.
		The target has eigenvalue ratio $Z^m$, so its translation length is $2(N-1)m$ by~\eqref{eq:block-Z} and Serre~\cite[Chap.~II, pp.~97--101, 108]{Serre}.
		Thus, by the triangle inequality, we have $2a_Q\ge2(N-1)m$.
		Since $a_P+a_Q\le\ell=(N+3)m$, we have $(N-1)m\le a_Q\le(N+3)m$ and $0\le a_P\le4m$.

		By Lemma~\ref{lem:retained-points}, we have $\deg\psi>m/2$ for the function $\psi$ of~\eqref{eq:sv}, and there are at least $N\deg\psi-8m$ distinct retained values of $Z$.
		For each of these values, choose a triangular specialization as in Appendix~\ref{app:forcing-counts}.
		In the original coordinates, the matrix $Q$ is lower triangular with diagonal ratio $\psi^{-1}$, and $Z=x^2/\psi^{N+1}$.
		Comparing the diagonal ratio $x^{a_P}\psi^{-a_Q}$ of the product with $Z^m$, we obtain
		\[
		x^{a_P-2m}=\psi^{a_Q-(N+1)m}.
		\]
		Both exponents have absolute value at most $2m$.
		By the degree estimates in the proof of Lemma~\ref{lem:retained-points}, clearing denominators in the difference of the two sides gives a polynomial in $Z$ of degree at most
		\[
		2m(\deg x+\deg \psi)\le6m^2<N\deg\psi-8m.
		\]
		This polynomial depends only on the letter counts.
		Thus it vanishes identically.
		At $Z=0$, the function $x$ is a unit and $\psi$ has a pole.
		Consequently $a_Q=(N+1)m$, and $a_P=2m$ since $x$ is nonconstant.
	\end{proof}

	\paragraph{Step 2. Coarse localization and degree separation.}
	We locate each $k_j$ near a multiple of $N$.
	The bound on the remainder allows us to remove the relation
	$\nu=\tau^N$ and treat $\tau$ and $\nu$ as independent
	variables.

	In $\F_p(\tau,\nu)$, define $Z$ by~\eqref{eq:block-Z} and $P$ by~\eqref{eq:independent}.
	Let $Q\coloneq H_\tau$, $V\coloneq H_\nu$, and $B\coloneq QPV$.
	Upon substituting $\nu=\tau^N$, the matrix $V$ represents $Q^N$.
	Let $\rho\coloneq x\nu(\tau-1)/(1-\nu)$ and $\bar B\coloneq B/\rho$.
	In these coordinates we express the affine target as a linear combination of $I$, $P$, and $\bar B$,
	\begin{equation}\label{eq:lifted-target}
		\mathcal T\coloneq I+\frac{Z^m-1-(Z/x-1)T}{x-1}(P-I)+T(\bar B-I).
	\end{equation}

	\begin{lemma}
		\label{lem:coarse-lift}
		For each word as in Lemma~\ref{lem:block-counts}, there are integers $r_j$ and $u_j$ such that
		\[
		\begin{aligned}
			k_j&=Nr_j+u_j,\\
			0&\le r_0\le\dotsb\le r_{2m-1}\le m,\\
			|u_j|&\le3m^2
		\end{aligned}
		\]
		for all $j<2m$.
		Moreover, for independent $\tau$ and $\nu$, the matrix
		\begin{equation}\label{eq:lifted-word}
			\mathcal W\coloneq
			\left(\prod_{j<2m} (H_{\tau^{u_j}\nu^{r_j}}P
			H_{\tau^{u_j}\nu^{r_j}}^{-1})\right)
			H_{(\tau\nu)^m}
		\end{equation}
		is projectively equal to $\mathcal T$.
		The factors are ordered by increasing $j$.
	\end{lemma}

	The proof of coarse localization again uses the triangular
	specializations from Step~1.
	At each retained point we obtain two triangular identities,
	involving $\psi^{k_j}$ and $\psi^{-k_j}$, respectively.
	For the second, we conjugate by $H_{w_0}$ before specializing.
	After interpolation, a large gap would isolate a nonempty
	set $J$ of indices by Lemma~\ref{lem:power-separation}.
	In Appendix~\ref{app:forcing-coarse} we show that the two
	identities then make $\sum_{j\in J}z^j$ divisible by both
	polynomials in the following lemma.
	Their least common multiple has degree too large to divide
	this nonzero polynomial.

	\begin{lemma}\label{lem:reciprocal-gap}
		Let $H(z)\coloneq F(z^4)-z G(z^4)$.
		Obtain $H_0$ from $H$ by removing all factors $z$ and $z-1$, and let $H_0^*(z)\coloneq z^{\deg H_0}H_0(1/z)$.
		Then $\deg\operatorname{lcm}(H_0,H_0^*)>2m-1$.
	\end{lemma}

	\begin{proof}
		Let $H^*(z)\coloneq z^{4D+1}H(1/z)$.
		By~\eqref{eq:char2-form}--\eqref{eq:char2-gap} and~\eqref{eq:odd-form}, the polynomial $H$ has degree $4D+1$ and nonzero constant term.
		For $p=2$, the point one is a simple zero since $F(1)=G(1)=1$ and $H'(1)=-G(1)$.
		For odd $p$, we have $F(1)=0$ and $G(1)\ne0$, and thus $H(1)\ne0$.

		Let $b_1\coloneq b_0$ for $p=2$, and $b_1\coloneq w$ for odd $p$.
		Among the first $b_1$ coefficients of each of $F$ and $G$, only the constant coefficient is nonzero.
		Among the last $b_1$, only the leading coefficient is nonzero.
		The endpoint coefficients of $F$ and $-G$ agree.
		Thus $H-H^*$ is divisible by $z^{4b_1}$ and has degree at most $4D+1-4b_1$.

		If $H=H^*$, then $F(S)=-S^DG(1/S)$.
		For $p=2$ the coefficients at $b_0$ differ by~\eqref{eq:char2-blocks} and~\eqref{eq:char2-gap}, and for odd $p$ the values at one differ.

		Since $H(0)\ne0$, the polynomial $z^{4b_1}\gcd(H,H^*)$ divides the nonzero polynomial $H-H^*$.
		Thus $\deg\gcd(H,H^*)\le4D+1-8b_1$.
		The polynomials $H_0$ and $H_0^*$ have degree at least $4D$, and their greatest common divisor divides $\gcd(H,H^*)$.
		Since $b_1\ge w>0$, we have
		\begin{align*}
			\deg\operatorname{lcm}(H_0,H_0^*)
			&\ge 8D-(4D+1-8b_1)\\
			&=4D+8b_1-1>2m-1.\qedhere
		\end{align*}
	\end{proof}

	Once the $u_j$ are bounded, the cross products
	$a_i b_j-a_j b_i$ testing proportionality of the entry lists
	of $\mathcal W$ and $\mathcal T$ have $\tau$-degree less
	than $N$ after clearing denominators.
	Distinct monomials $\tau^a\nu^b$ with $0\le a<N$ then
	give distinct powers $\tau^{a+Nb}$.
	Thus substitution of $\nu=\tau^N$ is injective on these
	polynomials (Appendix~\ref{app:forcing-coarse}).

	\paragraph{Step 3. Fine localization.}
	Let $e_j\coloneq u_j-r_j$, so that $k_j=(N+1)r_j+e_j$.
	We use the two independent variables to reduce the possible
	offsets to the two allowed by the block structure.

	\begin{lemma}\label{lem:fine-position}
		Under the hypotheses and conclusions of Lemma~\ref{lem:coarse-lift}, we have $e_j\in\{0,1\}$ for all $j<2m$.
	\end{lemma}

	In Appendix~\ref{app:forcing-fine} we substitute
	$\tau=\pi^{-1}$ and $\nu=\pi/\zeta$.
	For the $j$th factor, the bases indexed by $e_j$ and
	$e_j-1$ give invertible triangular reductions at $\pi=0$.
	Our aim is to use basis zero throughout, without having
	to change basis between factors.

	Suppose that we must change basis.
	Multiply by the inverse target and group each change with
	the factors up to the next change, reading cyclically.
	After rescaling, each group has rank-one reduction.
	In every cyclic ordering the product of these reductions
	is zero, so by Frobenius's rank inequality some consecutive
	pair has zero product.
	There are at least two such pairs, since each junction is
	omitted in one ordering.

	For each internal pair with zero product, the intervening
	factors span an interval of width at least $2D$.
	The widths sum to at most $m=2(D+w)<4D$.
	Hence at most one internal pair can have zero product.
	The pair joining the two ends must therefore also have
	zero product, giving the expression excluded by the
	following lemma.

	\begin{lemma}\label{lem:end-value}
		In the notation of Appendix~\ref{app:polynomial-forms}, let $(a,b)\coloneq(D,h_0)$ for $p=2$ and $(a,b)\coloneq(u,m_0)$ for odd $p$.
		Let $e\coloneq\lfloor a/2\rfloor-b-w-2$.
		There are no polynomials $f_1$, $g_1$, $f_2$, and $g_2$ in $\F_p[x,Z]$ of $Z$-degree at most $e$ such that, after substitution of $x=F(Z^2)/G(Z^2)$, the denominators $g_1$ and $g_2$ are nonzero and
		\[
		(Z/x-1)T=\frac{f_1}{g_1}-Z^m\frac{f_2}{g_2}.
		\]
	\end{lemma}

	Clearing denominators would leave a nonzero coefficient
	in the gap about the isolated coefficient of the normal form
	(Appendix~\ref{app:marker-rigidity}).
	Thus we can use basis zero throughout the word.

	\paragraph{Step 4. Unique parsing.}
	All copies of $P$ are now at allowed positions, but
	some interior positions could be empty and others could
	contain several copies.
	We must show that each contains precisely one copy of $P$.
	Subtracting one from each multiplicity gives exponents
	that may be negative, but are at least $-1$.
	The following lemma prevents the contributions from such
	departures from canceling.
	For integers $n\ge-1$, let $J_n(x)\coloneq(x^n-1)/(x-1)$.

	\begin{lemma}\label{lem:signed-sum}
		Let $1\le k\le m+1$.
		Let $n_0,\dotsc,n_{k-1}$ be integers greater than or equal to $-1$, not all zero.
		For each $0\le i\le k$, let $t_i\coloneq\sum_{j<i}n_j$.
		Then
		\[
		\sum_{i<k} Z^i x^{t_i}J_{n_i}(x)\ne0.
		\]
	\end{lemma}

	\begin{proof}
		Recall that $x=F(Z^2)/G(Z^2)$.
		Assume that the sum vanishes.
		Multiplying by $x-1$, we have
		\begin{equation}\label{eq:signed-differences}
			\sum_{i<k} Z^i(x^{t_{i+1}}-x^{t_i})=0.
		\end{equation}
		Let $I_i$ be one if $t_i$ is the minimum of $t_0,\dotsc,t_k$, and zero otherwise.
		By Lemma~\ref{lem:power-separation} applied to~\eqref{eq:signed-differences}, there is a polynomial $M$ such that
		\[
		\Delta\coloneq\sum_{i<k} Z^i(I_{i+1}-I_i)=F(Z^2)M.
		\]
		Since the $t_i$ are not all equal, the indicators take both values, and thus $\Delta\ne0$.
		It follows that $M\ne0$ and $\deg M\le k-1-2D\le2w$.

		\emph{Case $p=2$.}
		By~\eqref{eq:char2-form} and~\eqref{eq:char2-blocks}, we have $F(Z^2)\equiv G(Z^2)\equiv1+Z^{2b_0}\pmod{Z^{4b_0}}$.
		Thus $x-1$ is nonzero of order at least $4b_0$ at zero.
		Since $x$ is a unit in the formal power series ring, we have $x^t\equiv1+t(x-1)\pmod{(x-1)^2}$ for every integer $t$.
		Dividing~\eqref{eq:signed-differences} by $x-1$, we obtain
		\[
		\sum_{i<k}Z^in_i\equiv0\pmod{Z^{4b_0}}.
		\]
		For each $i<\min(k,4b_0)$, the integer $n_i$ is even, and thus nonnegative since $n_i\ge-1$.
		The sequence $t_0,\dotsc,t_{\min(k,4b_0)}$ is nondecreasing.
		Consequently the indicator of the minimum changes at most once there.
		But $\Delta\equiv M+Z^{2b_0}M\pmod{Z^{4b_0}}$ has at least two nonzero coefficients below $4b_0$, since $M\ne0$ and $\deg M\le2w<2b_0$.
		This is a contradiction.

		\emph{Case $p$ odd.}
		By~\eqref{eq:odd-form}, we have $F(Z^2)=-(1-Z^{2u})(1-Z^{2hu})$.
		Evaluating $\Delta=F(Z^2)M$ at one gives $I_k=I_0$.
		Let $B_0\coloneq\sum_{i<k}Z^i(I_{i+1}-I_0)$.
		Then $(1-Z)B_0=\Delta$, and the coefficients of $B_0$ are all in $\{0,1\}$ or all in $\{0,-1\}$.
		Canceling $1-Z$, we have
		\[
		B_0=Q_0-Z^{2hu}Q_0,
		\]
		where $Q_0\coloneq-J_{2u}(Z)M$.
		Since $Q_0\ne0$ and $\deg Q_0\le2u-1+2w<2hu$, the polynomial $B_0$ has two opposite nonzero coefficients, a contradiction.
	\end{proof}

	We choose coordinates in which a missing or extra interior
	letter contributes a lower triangular factor involving
	an element transcendental over $\F_p(Z)$, whereas the
	target is upper triangular over $\F_p(Z)$.

	\begin{lemma}\label{lem:departure-basis}
		For the independent variables of Lemma~\ref{lem:coarse-lift}, let $D'\coloneq PB$ and $C'\coloneq V^{-1}PV$.
		There is a basis in which
		\[
		\begin{aligned}
			P&=\begin{pmatrix}x&1\\0&1\end{pmatrix},\\
			C'&=\begin{pmatrix}x&0\\\Xi&1\end{pmatrix},\\
			D'&=\rho H_Z,
		\end{aligned}
		\]
		where $\Xi$ is transcendental over $\F_p(Z)$.
	\end{lemma}

	In Appendix~\ref{app:forcing-parsing} we take an eigenbasis of $D^\prime$ and use the trace of $QV$ to establish transcendence.

	\begin{proof}[Proof of Proposition~\ref{prop:block-forcing}]
		Apply Lemmas~\ref{lem:block-counts}, \ref{lem:coarse-lift}, and~\ref{lem:fine-position}.
		Let $a_i$ and $c_i$ count the copies of $P$ at positions $(N+1)i$ and $(N+1)i+1$, respectively.
		Since $a_Q=(N+1)m$, we have $c_m=0$.
		The positions $k_j$ are nondecreasing and each $e_j$ is zero or one.
		Thus the pairs $(r_j,e_j)$ occur in lexicographic order.
		Since $\tau^{u_j}\nu^{r_j}=(\tau\nu)^{r_j}\tau^{e_j}$, we can write~\eqref{eq:lifted-word} as
		\begin{equation}\label{eq:departures}
			\begin{aligned}
				\mathcal W
				&=\left(\prod_{i=0}^{m-1}(P^{a_i}QP^{c_i}V)\right)P^{a_m}\\
				&=\left(\prod_{i=0}^{m-1}(P^{a_i-1}D'(C')^{c_i-1})\right)P^{a_m}.
			\end{aligned}
		\end{equation}
		The factors $(C')^{c_i-1}$ in the second expression
		record precisely the departures we must exclude.

		In the basis of Lemma~\ref{lem:departure-basis}, move all
		the factors $D'$ in~\eqref{eq:departures} to the right,
		obtaining $\mathcal W=M(D')^m$.
		The matrix $M$ is the product of successive powers of
		\[
		\begin{aligned}
			P_i&\coloneq\begin{pmatrix}x&Z^i\\0&1\end{pmatrix},\\
			C_{i+1}&\coloneq\begin{pmatrix}x&0\\\Xi Z^{-i-1}&1\end{pmatrix},
		\end{aligned}
		\]
		with exponents $a_i-1$ and $c_i-1$, respectively, followed by $P_m^{a_m}$.
		Omit zero powers and group consecutive factors of the same triangular form.
		In each group the indices increase strictly and differ by at most $m$.

		For exponents $n_i$, the upper right entry of an upper triangular group is $\sum_i Z^i x^{\sum_{j<i}n_j}J_{n_i}(x)$ by~\eqref{eq:weighted-sum}, since a power $n$ of $[x,v]$ is $[x^n,vJ_n(x)]$ also for $n=-1$.
		For a lower triangular group, transpose the product, reversing the order, to obtain the same expression with $Z^i$ replaced by $\Xi Z^{-i}$ and the prefix sum by $\sum_{j>i}n_j$.
		In each case factor out the first weight in the resulting order and insert zero exponents at missing indices.
		Lemma~\ref{lem:signed-sum} applies, since the list has length at most $m+1$ and every exponent is at least $-1$.
		Thus the upper right entries are nonzero and the lower left entries are nonzero multiples of $\Xi$ over $\F_p(Z)$.

		Since $\bar B=P^{-1}H_Z$, the target $\mathcal T$ is upper triangular over $\F_p(Z)$ with diagonal $(Z^m,1)$.
		By the letter counts, $\det M=1$, so projective equality gives $M=\pm\mathcal T H_{Z^{-m}}\in\mathrm{GL}_2(\F_p(Z))$.

		We can now exclude any lower triangular groups involving
		$\Xi$ by a normal form theorem.

		By Nagao's theorem, after interchanging coordinates, the group $\mathrm{GL}_2(\F_p(Z)[\Xi])$ is the amalgam of $\mathrm{GL}_2(\F_p(Z))$ and the lower triangular subgroup over their intersection~\cite[Chap.~II, Thm.~6]{Serre}.
		Our grouped product is reduced, since each upper triangular group is nondiagonal and each lower triangular group is nonconstant.
		By the normal form theorem~\cite[Chap.~I, Thm.~2]{Serre}, no lower triangular group occurs.
		Thus $c_i=1$ for all $i<m$.
		Returning to $\nu=\tau^N$, we obtain $m$ blocks $QPQ^N$.
		By Lemma~\ref{lem:block-counts}, the remaining $m$ copies of $P$ form the single-letter blocks.
		The decomposition is unique, since we must group successive occurrences of $Q$ into sets of $N+1$.
	\end{proof}

	\subsubsection{Finite-field realization and generation}
	\label{subsec:finite-field}

	So far we have the required words over a rational function
	field, up to scalar multiples.
	We must pass to a finite field without introducing any
	new bounded preimages, and obtain a pair that generates
	the special linear group.

	\begin{proposition}
		\label{prop:specialization}
		For the data of Proposition~\ref{prop:block-forcing} and every admissible $n>\ell^2$, we can specialize $t$ to an element of $\F_{p^n}$ in deterministic polynomial time in $n$, preserving exactly the words of length at most $\ell$ attaining the projective target.
	\end{proposition}

	In the proof (Appendix~\ref{app:specialization}) we choose
	coordinates in which all cross products testing projective
	equality are polynomials in $t^2$ of degree at most $\ell^2$.
	Choosing $t^2$ of degree $n>\ell^2$ over $\F_p$ ensures
	that none of the nonzero comparison polynomials vanish.
	One specialization thus preserves every bounded-word
	comparison at once.

	It remains to ensure generation.
	By the generation criterion of Section~\ref{subsec:validity}, if $n>2$, a diagonal matrix $\operatorname{diag}(\chi,\chi^{-1})$ with $\chi^2\notin\{1,-1\}$ and a matrix $Q\in\SL(K)$ with both off-diagonal entries nonzero and $\F_p((\operatorname{tr}Q)^2)=K$ generate $\SL(K)$.
	Indeed, both traces are nonzero, and the left side of the second test differs from $4$ by $-Q_{12}Q_{21}(\chi-\chi^{-1})^2$ by the fundamental equation of McCullough and Wanderley~\cite[p.~493]{MW}.

	\begin{lemma}\label{lem:fullpair}
		For the data of Proposition~\ref{prop:block-forcing}, we can construct a finite field $K$ of characteristic $p$, a generating pair $(P,Q)$ of $\SL(K)$, and a target $C\ne I$ whose preimages of length at most $\ell$ correspond bijectively to the affine words of Lemma~\ref{lem:interleaved}.
		The construction and both directions of the bijection take polynomial time.
	\end{lemma}

	\begin{proof}
		We can even prescribe any admissible $n>\ell^2$ and any trace $t$ of $Q$ with $\F_p(t^2)=\F_{p^n}$, allowing time polynomial in $n$ and the circuit size.
		Use the construction in the proof of Proposition~\ref{prop:specialization} (Appendix~\ref{app:specialization}), with the prescribed trace if given.
		Denote the specialization of $P$ in~\eqref{eq:physical} by $P_0\coloneq\operatorname{diag}(x,1)$, keeping the notation for the other specialized quantities.
		Compute $\chi\in K$ with $\chi^2=x$ as in that proof, and let
		\[
		P\coloneq\chi^{-1}P_0=\operatorname{diag}(\chi,\chi^{-1}).
		\]
		Then $\det P=1$, and $P$ has the same projective action
		as $P_0$.
		The letter counts determine which determinant-one lift
		of the projective target is attained.
		The upper left entries of $P$ and $QPQ^N$ are $\chi$ and
		$-c/\chi$, respectively.
		Thus the upper left entry of a product of $m$ blocks of each kind is $\delta\coloneq(-c)^m$, independently of the choice of $\chi$.
		Since $\delta^2=Z^m$, the unique determinant-one lift of $[Z^m,z_0T]$ with this entry is
		\[
		C\coloneq\begin{pmatrix}\delta&z_0T/\delta\\0&1/\delta\end{pmatrix}.
		\]
		By the proof of Proposition~\ref{prop:specialization}, the degree of $Z$ over $\F_p$ exceeds $m$.
		Thus $Z^m\ne1$, and in particular $C\ne I$.

		We show that the substitution $L_0\mapsto P$, $L_1\mapsto QPQ^N$ gives the bijection.
		Each bounded preimage of $C$ is a projective preimage.
		By Propositions~\ref{prop:specialization} and~\ref{prop:block-forcing}, the corresponding word over $\F_p(t)$ attains the projective target and has a unique decomposition into $m$ blocks of each kind.
		Since $z_0\ne0$, the decoded affine word attains $[Z^m,T]$ over $\F_p(Z)$.
		Conversely, each affine word of Lemma~\ref{lem:interleaved} expands to a word of length $\ell$ attaining the projective target.
		By the calculation of the upper left entry, its product is $C$.
		In particular, every bounded preimage has $2m$ copies of $P$ and $(N+1)m$ copies of $Q$.

		Since $n>\ell^2>2$, $\chi^2=x\notin\{1,-1\}$, $w_0\ne0$, and $\F_p(t^2)=K$, the pair generates $\SL(K)$ by the criterion preceding the lemma.

		By Appendix~\ref{app:size-bounds} we can take $n=O_p(m^8)$, so the field description, the unary bound, and the words have polynomial size.

		Substitution and its inverse take linear time in the expanded word length, since successive groups of $N+1$ occurrences of $Q$ identify the long blocks.
	\end{proof}

	\emph{The choice of trace.}
	For the normalized pair in the proof of Lemma~\ref{lem:fullpair}, the condition $\F_p(t^2)=K$ is also necessary.
	For $t\ne0$, Appendix~\ref{app:specialization} conjugates its projective image into $\mathrm{PGL}_2(\F_p(t^2))$, whose order for a proper subfield is smaller than that of $\mathrm{PSL}_2(K)$.
	For $t=0$, the unnormalized matrices, if defined, already have entries in $\F_p$.

	\section{Proof of the universality theorem}
	\label{sec:universality-proof}

	The construction so far allows the generators to depend on
	the circuit.
	We now show how to fix them in advance, along with the
	length bound, so that the circuit and its data affect
	only the upper right entry of the target.

	\subsection{From circuits to bounded preimages}
	\label{subsec:compose-bijections}

	For each fixed prime $p$, the four bijections of
	Lemmas~\ref{lem:param}, \ref{lem:exponents},
	\ref{lem:interleaved}, and~\ref{lem:fullpair} take accepting
	inputs successively to disjoint polynomial pairs, integer
	exponent solutions, affine words, and bounded matrix words.
	Their composition gives~\eqref{eq:goal-bijection}, with
	$A_0\coloneq P$ and $A_1\coloneq Q$.
	Both directions take polynomial time, and every word on
	the right has $2m$ zeros and $(N+1)m$ ones.

	\subsection{Fixing the generating pair and length bound}
	\label{subsec:common-pair}

	\begin{proof}[Proof of Theorem~\ref{thm:universality}]
		\emph{A common layout.}
		Of the four polynomials, only $F$ and $G$ enter the
		definition of the generators.
		To keep $F$ and $G$ fixed, we use the same arrangement of
		local tests for all circuits of a given size bound.
		Each input or gate output is grouped with the gate arguments
		that read it.
		A permutation cycles the positions in each group, and
		requiring the assignment to be invariant under that
		permutation imposes the wiring conditions.
		We route the permutation on a fixed grid, using control bits
		to specify the route.
		Appendix~\ref{app:grid} gives the construction.

		\emph{The size bound.}
		We give the precise bound on the circuit size, first for
		$p=2$.
		For some constant $\kappa>0$ we can accommodate every size
		\[
		s\le\frac{n^{1/8}}{(\log n)\exp(\kappa\sqrt{\log\log n})}.
		\]
		Let $b\ge4$ and $r\ge1$ be integers.
		For a sufficiently large fixed integer $\Gamma_1$, let
		\[
		g_2(r)\coloneq r\,2^{\Gamma_1\lceil\sqrt{\log_2(2r+1)}\rceil}.
		\]
		For odd $p$, replace the factor $\log n$ in the denominator by $(\log n)^3$ and obtain $g_p(r)$ from $g_2(r)$ by replacing the initial factor $r$ by $r^3$.
		The proof is the same in both cases.

		The grid has $b^r$ points.
		By Lemma~\ref{lem:grid} in Appendix~\ref{app:grid}, we
		can take the same $F$, $G$, and $w$ for all NAND circuits
		with at most $b^r$ inputs and at most $b^r$ gates, with
		$m=O_p(b^{r+1}g_p(r))$.
		The eighth power comes from the length bound
		$\ell=(N+3)m=O_p(m^4)$, since $N=O_p(m^3)$, and
		the specialization requirement $n>\ell^2$.
		We can thus fix a positive integer $\Gamma_p$, depending
		only on $p$, with $\ell^2<\Gamma_p(b^{r+1}g_p(r))^8$.

		Fix a sufficiently large admissible degree $n$.
		Take $b\coloneq4$ and choose the largest $r$ satisfying
		$\Gamma_p(4^{r+1}g_p(r))^8\le n$.
		Then $r=O(\log n)$ and, by maximality,
		$4^r>(n/\Gamma_p)^{1/8}/(16g_p(r+1))$.
		Conversion to NAND gates increases circuit size by at most
		a fixed factor $\Gamma_0\ge1$, including two negations if
		needed to make the output a gate output.
		We keep all inputs, including unused ones.
		Set $s_n\coloneq\lfloor4^r/\Gamma_0\rfloor$.
		The bounds on $4^r$ give $s_n=n^{1/8-o(1)}$ and cover
		the stated range for sufficiently large $\kappa$.

		\emph{The fixed pair.}
		On input $1^n$ we choose the field, trace, and square root
		as in the proof of Proposition~\ref{prop:specialization},
		independently of $X$ and $Y$.
		By~\eqref{eq:Zc}, \eqref{eq:physical}, and the proof of
		Lemma~\ref{lem:fullpair}, the generating pair, the bound
		$\ell$, the letter counts $2m$ and $(N+1)m$, and the
		elements $z_0$ and $\delta\coloneq(-c)^m$ are now fixed.

		Only $X$ and $Y$ remain to be chosen when the circuit and
		its data are given.
		Appendix~\ref{app:grid} verifies the required normal
		forms and the bijection with accepting inputs.
		Prescribe the data inputs and apply~\eqref{eq:goal-bijection}
		to the remaining inputs.
		The resulting target differs from $I$ and has the form
		\[
		C=\begin{pmatrix}\delta&C_{12}\\0&\delta^{-1}\end{pmatrix}.
		\]

		\emph{The data inputs.}
		We now make explicit how the varying entry depends on the
		data.
		Let $\gamma_{\mathcal C}$ be the upper right entry for
		the data $0^d$.
		We show that there is a nonzero $\lambda\in K$, independent
		of the circuit, such that
		\[
		C_{12}=\gamma_{\mathcal C}+\lambda\sum_{i<d}\omega_i Z^{2i}.
		\]
		Denote by $\Delta$ the change from $0^d$ to $\omega$.
		By~\eqref{eq:dilate} and the formula $C_{12}=z_0T/\delta$ in the proof of Lemma~\ref{lem:fullpair}, we have
		\[
		\Delta C_{12}=\frac{z_0}{\delta}(1-x)
		\bigl(\Delta X(Z^2)-x\Delta Y(Z^2)\bigr).
		\]
		In the grid encoding, the $d$ data bits are the first
		$d$ values in one family of control bits, at consecutive
		sites.
		Let $e$ be the position reserved for the first of these
		sites, even when $d=0$.
		This position is independent of the circuit.

		For $p=2$, we have $e=8b_0+w+a_f$, where $f$ is the data family.
		By~\eqref{eq:char2-form} and the tests in~\eqref{eq:shift-family}, we have
		\[
		\Delta X(S)=\Delta Y(S)=S^e\sum_{i<d}\omega_i S^i.
		\]
		For odd $p$, the data family has center $e$, and varying the data leaves the set of prescribed sites unchanged.
		By~\eqref{eq:odd-form} and~\eqref{eq:odd-Y}, we have
		\[
		\begin{aligned}
			\Delta X_0(S)&=-S^e\sum_{i<d}\omega_i S^i,\\
			\Delta X(S)&=0,\\
			\Delta Y(S)&=\mathcal B(S^h)\Delta X_0(S).
		\end{aligned}
		\]
		Consequently, in both cases we can take
		\[
		\lambda\coloneq\frac{z_0}{\delta}(1-x)Z^{2e}
		\begin{cases}
			1-x,&p=2,\\
			x\mathcal B(Z^{2h}),&p>2.
		\end{cases}
		\]
		For odd $p$, the element $\mathcal B(Z^{2h})$ is a factor of the nonzero product $G(Z^2)$.
		Thus $\lambda\ne0$.

		\emph{The circuit and data together.}
		The same calculation shows that the circuit itself can
		be encoded in the varying entry by a fixed affine map.
		An \emph{affine cube} of dimension $r$ in $K$ is the image
		of $\bits^r$ under a specified injective $\F_p$-affine map
		$\F_p^r\to K$.
		We use the coordinates given by this map.
		For each $1\le s\le s_n$ we can restrict $C_{12}$ to one
		affine cube of dimension $O_p(s\log(s+1))$ for all circuits
		of size at most $s$.

		In Appendix~\ref{app:grid} the circuit and its data change
		only the prescribed values of control bits at fixed test
		positions.
		Thus for changes $\Delta z_j$ of these bits at positions
		$e_j$, the same calculation gives
		\[
		\Delta C_{12}=\lambda Z^{-2e}\sum_j\Delta z_j Z^{2e_j}.
		\]
		To see this, replace $S^e\sum_{i<d}\omega_iS^i$ throughout by $\sum_j\Delta z_j S^{e_j}$.
		The positions $e_j<m_*$ are distinct, so the directions are linearly independent over $\F_p$ since $[\F_p(Z):\F_p]>m=2m_*$.

		To obtain the desired dimension, we need not use the
		whole grid for a small circuit.
		We shall let the region in which controls may vary grow
		with $s$, so that each cube is a face of the next.

		Let $r'$ be the least positive integer with $4^{r'}\ge\Gamma_0s$.
		The first $4^{r'}$ points of the grid form a subgrid on
		the $r'$ least significant digits.
		Route each circuit on the smallest such subgrid for its
		size, using the phases of Alon, Chung, and Graham
		\cite[Thm.~4]{ACG} on these digits and the middle phase
		on the four positions.
		Use identity steps in the other phases and outside this
		subgrid, retaining the full row length $4^r$.
		Fix the routing controls for these identity steps
		independently of the circuit.
		At each unused point, the two arguments and the input
		are zero, the NAND output is one, and the permutation
		fixes all four positions.

		For all circuits of size at most $s$, allow the controls
		to vary only on the first $4^{r'}$ points in the $2r'+1$
		indicated phases, including the initial prescriptions.
		There are $d_s=O_p(4^{r'}r')=O_p(s\log(s+1))$ such bits,
		since each phase has eight rows and a bounded number of
		tracks.

		List first the value controls for position four at the
		first $4^{r'}$ points in row zero of the first phase.
		The affine formula above, with all other controls fixed,
		gives an injective affine map $\Phi_{n,s}\colon\F_p^{d_s}\to K$.
		Its constant term is obtained by setting the $d_s$ bits
		to zero in the target formula, whether or not these
		settings describe a circuit.
		The first $d$ bits are the data, and the circuit determines
		the remaining string $z_{\mathcal C,s}$.
		Thus $C_{12}=\Phi_{n,s}(\omega,z_{\mathcal C,s})$.
		As $s$ increases, more controls are allowed to vary, so
		each cube is a face of the next.
		We compute the map from $1^n$ and $s$, and the string
		from these and the circuit, in polynomial time in $n$.
	\end{proof}

	\subsection{Fixed formulas for the generators}
	\label{subsec:fixed-formulas}

	In the proof above, we fixed the side length $b=4$ and
	increased the number of grid coordinates $r$.
	If we instead fix $r$ and increase $b$, we can describe
	the generators by fixed rational formulas, at the cost
	of a slightly larger field degree.

	Fix a positive integer $r$.
	In the proof of Theorem~\ref{thm:universality} take the
	largest power $b$ of $p$ with
	$\Gamma_p(b^{r+1}g_p(r))^8\le n$.
	Since $pb$ fails this inequality, the bijection and the formula for the data inputs hold for circuits of size at most a constant times $n^{r/(8r+8)}$, where the constant depends only on $p$ and $r$.
	Thus we can take $n=O_{p,r}(s^{8+8/r})$, and we may choose $r$ so that $8/r\le\varepsilon$.

	In the field $K$, take $v$ as in Appendix~\ref{app:specialization},
	and choose $\iota$ with $\iota^2=-1$, taking $\iota=1$
	for $p=2$.
	We show that there are two fixed matrices of rational
	functions over $\F_p$ whose values at
	\[
	\bigl(\iota,v,v^b,v^{b^2},\dotsc,v^{b^{4(r+1)}}\bigr)
	\]
	are the ordered generating pair.
	Thus, apart from a square root of $-1$, we use just one field element and its successive images under the automorphism $z\mapsto z^b$.
	For any defining polynomial, all but at most one translate of the residue class of the indeterminate by elements of $\F_p$ can serve as $v$.

	The key point is that the size parameters stabilize to
	polynomial expressions in $b$ for fixed $r$.
	By the proof of Lemma~\ref{lem:grid}, the integer $m$
	is a polynomial in $b$ of degree $r+1$.
	For all sufficiently large $b$, the least power $N$ of
	$p$ exceeding $5m^3$ has the form $N=q_0 b^{3(r+1)}$
	with $q_0$ a fixed power of $p$.
	To see this, divide $5m^3$ by $b^{3(r+1)}$.
	The quotient has a positive limit and is eventually constant or approaches its limit from one side.
	This also settles the case in which the limit is a power of $p$.
	The same stabilization of power-of-$p$ roundings is used for $R_0$, $b_0$ (in characteristic two), and $u$ (in odd characteristic) in the proof of Lemma~\ref{lem:grid}.

	With $t=v+v^{-1}$, Section~\ref{subsec:realizing-blocks} gives
	\[
	\begin{aligned}
		c&=\frac{v^N-v^{-N}}{v-v^{-1}},\\
		d&=v^N-cv.
	\end{aligned}
	\]
	For an integer polynomial $f(b)=\sum_{i=0}^{r+1} f_i b^i$, we have
	\[
	c^{f(b)}=\prod_{i=0}^{r+1}(c^{b^i})^{f_i}.
	\]
	In the formula for $c^{b^i}$ we need just $v^{b^i}$ and $(v^{b^{3(r+1)+i}})^{q_0}$.
	By the proof of Lemma~\ref{lem:grid}, this suffices to evaluate $F(c^4)$ and $G(c^4)$ and, in odd characteristic, $\mathcal A(c^4)$ and $\mathcal B(c^4)$.
	For $p=2$ it also suffices to evaluate $F(c^2)$ and $G(c^2)$.
	The square root in Appendix~\ref{app:specialization} now uses only fixed powers, since $h$ is constant in odd characteristic.
	Substitute in~\eqref{eq:physical} and normalize as in the proof of Lemma~\ref{lem:fullpair}.

	\emph{Consecutive powers.}
	For a fixed size bound $s$ we can also require all
	directions of the cube to be consecutive powers of $Z^2$
	multiplied by $\lambda$, using the construction for
	circuits of size $O(s\log(s+1))$.
	The idea is to encode the wiring itself as additional
	data for one universal circuit.
	Pad to $s$ data and $s$ witness inputs, ignoring the extra data and requiring the extra witness bits to vanish.
	By Valiant's construction~\manycite{{ValiantUC}{Abstract},{AGKS}{Thms.~3--4, \S~4}}, one circuit of size $O(s\log(s+1))$ simulates all the padded circuits, with both the circuit and its programs computable in polynomial time.
	Indeed, bounded fan-in and fan-out cost only $O(s)$ gates since the basis is fixed and we count wires.
	Use the program bits as additional data inputs following the $s$ data bits, and apply the data formula in the proof of Theorem~\ref{thm:universality}.
	Fixing the program and setting the data padding to zero gives the required face, with the witness bijection obtained by appending or deleting the forced zeros.
	Taking $8/r<\varepsilon$ in the fixed-formula construction still gives $n=O_{p,\varepsilon}(s^{8+\varepsilon})$.

	\subsection{Optimal dimension of the cube}
	Let $1\le s\le s_n$, with $s_n$ as in the proof of Theorem~\ref{thm:universality}.
	We require one affine cube for all circuits of size at most $s$, with $C_{12}=\Phi(\omega,z_{\mathcal C})$, where the circuit alone determines $z_{\mathcal C}$.
	\begin{proposition}\label{prop:universal-lower}
		The least possible dimension of the resulting affine cube is $\Theta(s\log s)$.
	\end{proposition}

	\begin{proof}
		The proof of Theorem~\ref{thm:universality} gives the
		upper bound.
		For the lower bound, we count the distinct Boolean
		functions that must be encoded, rather than the circuits
		computing them.
		Let $d_s$ be the dimension of any such cube.
		We use only circuits with no witness inputs and at most $\lceil2\log_2 s\rceil$ data inputs.
		By Lupanov's theorem~\cite[Thm.~2.1]{GIIKKT}, every Boolean function of $d$ bits has a circuit of size at most $c2^d/d$ for a fixed $c$.
		Changing the basis and counting wires cost only a constant factor.
		Take the largest $d$ with $c2^d/d\le s$.
		Then $2^d=\Theta(s\log s)$ and $d\le 2\log_2 s$ for large $s$.

		Two circuits that fix the same last $d_s-d$ coordinates give the same target on every input and thus compute the same function.
		Thus $2^{d_s-d}\ge 2^{2^d}$, and $d_s\ge d+2^d=\Omega(s\log s)$.
	\end{proof}

	\subsection{Polynomially balanced relations}
	\label{subsec:relations}

	We extend the theorem from circuits to polynomially balanced
	relations by using a circuit for the verifier.
	To preserve the bijection, we first encode witnesses of
	different lengths by strings of one fixed length.

	Let $R$ be a polynomial-time decidable relation.
	For inputs of length $d$, let $b_R(d)$ be a nonnegative
	integer-valued polynomial bound on the witness length.
	Encode each string $y$ of length at most $b_R(d)$ by
	$y1 0^{b_R(d)-|y|}$, a bijection onto the nonzero strings
	of length $b_R(d)+1$, inverted by deleting the last one
	and the subsequent zeros.
	The test rejects the zero string, and otherwise decodes
	$y$ and evaluates $R(\omega,y)$.
	Use a deterministic multitape Turing machine with one-dimensional tapes and a polynomial time bound $T=T(d)\ge d+b_R(d)+2$ for the test, including decoding.
	By the uniform circuit simulation of Pippenger and Fischer~\manycite{{PF}{Thm.~4},{Shalunov}{Thm.~9}}, we can construct in polynomial time from $1^d$ a circuit $\mathcal C$ of size $O(T\log T)$ with $d$ data inputs and $b_R(d)+1$ witness inputs.
	On the input $\omega\#z$ fix the separator at position $d$, numbering from zero, and leave all $b_R(d)+1$ bits of $z$ free.
	Bounded fan-in gives the same order of magnitude for the number of wires.

	Thus Theorem~\ref{thm:universality} applies to $R$ for every admissible $n\ge P_R(d)$, for some polynomial $P_R$, with the same pair for all relations and lengths that fit.
	Prescribe $\omega$ and compose the encoding with the bijection of the theorem.
	For a reduction we can take the least even $n\ge P_R(d)$.
	More precisely, the bound in the proof of Theorem~\ref{thm:universality} gives $n=T^8(\log T)^{16+o(1)}$ for $p=2$ and $n=T^8(\log T)^{32+o(1)}$ for odd $p$.

	\section{Complexity}
	\label{sec:complexity-consequences}

	We now derive the complexity results from the universality
	theorem, for bounded preimages and for shortest representatives.
	Throughout this section, $p$ is fixed and length bounds are
	given in unary unless otherwise stated.
	We use a fixed deterministic polynomial-time implementation
	of the construction in the proof of
	Theorem~\ref{thm:universality} (Section~\ref{subsec:common-pair}).

	\subsection{Decision, search, and counting}
	\label{subsec:search-complexity}
	\label{subsec:counting-complexity}
	\label{subsec:target-only}
	\label{subsec:binary-bound}

	The search problems for relations as in
	Section~\ref{subsec:relations} form $\FNP$, and their
	counting functions form Valiant's class
	$\#\mathrm P$~\cite[Def.~2.2]{ValiantPerm}.
	An ASP reduction consists of a polynomial-time map of
	instances and, for each instance, a polynomial-time
	bijection of the corresponding solution sets
	\cite[Defs.~2.5, 3.1]{YatoSeta2003}.
	Such a reduction is parsimonious: it preserves the number
	of solutions.
	It also gives a search reduction if the inverse bijection
	is computable in polynomial time.
	Both the bijection and its inverse may use the original
	instance.

	By universality, we obtain completeness for all three
	problems even without supplying the field, the generating
	pair, or the length bound separately.

	\begin{proposition}\label{prop:target-only}
		Even when the only input is the coefficient vector of the upper right entry of the target, decision is $\NP$-complete, search is $\FNP$-complete and ASP-complete, and counting is $\#\mathrm P$-complete under parsimonious polynomial-time reductions.
	\end{proposition}

	\begin{proof}[Proof of Proposition~\ref{prop:target-only} and Corollaries~\ref{cor:fnp} and~\ref{cor:sharp-p}]
		For a full instance, bounded preimages have polynomial
		length and can be verified in polynomial time
		(Section~\ref{subsec:validity}).
		For an input vector in $\F_p^n$, its length $n$ determines
		the rest of the instance.
		If $n$ is inadmissible or below the threshold in
		Theorem~\ref{thm:universality}, we reject the vector.
		Otherwise we recover the field, the pair, $\ell$, and
		$\delta$ from $1^n$ in polynomial time, as in
		Section~\ref{subsec:common-pair}.
		For the field element $z$ represented by the vector, the
		target is $\left(\begin{smallmatrix}\delta&z\\0&\delta^{-1}\end{smallmatrix}\right)$.
		Thus the vector input also gives a relation in $\FNP$.

		For hardness, take any polynomially balanced,
		polynomial-time decidable relation and output the coefficient
		vector of the upper right entry obtained in
		Section~\ref{subsec:relations}.
		The bijection there gives an ASP reduction.
		It preserves the existence and the number of solutions,
		giving the decision and counting reductions.
		Its polynomial-time inverse gives the search reduction.
		Recovering the full instance gives the same reductions
		for \Preimage{}.
	\end{proof}

	\emph{Binary bounds.}
	For a binary bound, the same search and counting conclusions
	hold if we take as solutions only preimages of length at
	most $\min\{\ell,L_p(n)\}$.
	This restriction does not change the answer to the decision
	problem (Section~\ref{subsec:diameter}), and it preserves
	every solution in the reduction since
	$\ell<\ell^2<n\le L_p(n)$ by~\eqref{eq:specialization-budget}
	and the proof of Theorem~\ref{thm:universality}.

	Without this restriction the binary-bound relation is not
	polynomially balanced and its counting function is outside
	$\#\mathrm P$.
	Indeed, for a fixed field and generating pair and
	$\ell=2^j$, some target has at least $2^\ell/|\SL(K)|$
	representatives of length $\ell$.
	On inputs of size $O(j)$ these lengths are exponential
	and the counts doubly exponential, whereas an $\FNP$
	relation has at most $2^{\mathrm{poly}(j)}$ solutions.

	\emph{Restricting the target.}
	We can further restrict the upper right entry to a set
	specified by far fewer than $n$ bits.

	\begin{proposition}\label{prop:affine-cube}
		For each $\varepsilon>0$, all conclusions of Proposition~\ref{prop:target-only} hold with the varying entry restricted to a prescribed affine cube of dimension at most $n^\varepsilon$.
	\end{proposition}

	\begin{proof}
		For each sufficiently large admissible $n$, we construct
		from $1^n$ a single cube of dimension $r$ for all circuits
		of size at most $s=\Theta(r/\log r)$.
		Take an integer $a>8$ with $1/a\le\varepsilon$ and let
		$r\coloneq\lfloor(n/2)^{1/a}\rfloor$.
		Take the largest $s$ with $cs\lceil\log_2(s+1)\rceil\le r$
		for a sufficiently large fixed integer $c$.

		Use the universal circuit $\mathcal U$ of
		Section~\ref{subsec:fixed-formulas} for this $s$, treating
		the program as additional data.
		By the choice of $c$ we can pad its data list, including
		the program, to $r$ bits.
		As $1/a<1/8$, its size $O(r)$ is within the bound of
		Theorem~\ref{thm:universality}.
		By the data formula in the proof of Theorem~\ref{thm:universality}, the required cube is the image of $\bits^r$ under
		\[
		\xi\longmapsto\gamma_{\mathcal U}+\lambda\sum_{i<r}\xi_i Z^{2i}.
		\]
		Its directions form a subset of the linearly independent control directions in that proof.
		For each simulated circuit, fix the program and set all data padding to zero.
		This fixes the last $r-d$ bits and preserves the witness bijection, since the extra witness bits are forced to be zero.

		For the restricted problem, we reject vectors outside the
		cube.
		By injectivity, linear algebra and a test for binary
		coordinates recover the parameters or reject the vector.
		For a circuit of size $t$ in Section~\ref{subsec:relations},
		choose the least $r\ge ct\lceil\log_2(t+1)\rceil$ above the
		fixed threshold and take $n\coloneq2r^a$.
		This gives the reductions of Proposition~\ref{prop:target-only}.

		In fact, we need only supply the $r$ parameter bits, rather
		than the field element they encode.
		Given these bits, use the same degree $n\coloneq2r^a$,
		rejecting lengths below the threshold.
		The reduction outputs the parameters just constructed,
		and we recover the full instance in polynomial time in $r$.
	\end{proof}

	The order $r=\Theta(s\log s)$ is optimal for such a
	common encoding of circuits of size at most $s$
	(Proposition~\ref{prop:universal-lower}).

	\emph{Limits on the restriction.}
	How far can we restrict the set of permitted targets
	while retaining hardness?
	If the target too is determined by $n$, the language of
	the corresponding unary inputs $1^n$ can be $\NP$-complete
	only if $\mathrm P=\NP$, by Berman's theorem
	\cite[Cor.]{Berman78}.
	More generally, by Mahaney's theorem
	\cite[Cor.~3.6]{Mahaney82}, the same holds for the
	coefficient-vector problem whenever only polynomially
	many vectors are permitted up to degree $n$.
	In particular, a prescribed affine $\F_p$-subspace of
	dimension $O(\log n)$ at each degree contains only
	$p^{O(\log n)}$ vectors, since $p$ is fixed.

	For ASP-completeness or parsimonious $\#\mathrm P$-hardness,
	there is an unconditional lower bound on the dimension
	of the prescribed cubes in the coefficient-vector problem:
	it must be at least $n^\eta$ for some $\eta>0$ and
	infinitely many $n$.
	Indeed, reduce the $\#\mathrm P$ function counting the $d$-bit strings lexicographically at most a given $d$-bit string.
	Its $2^d$ distinct positive values require $2^d$ distinct vectors of degrees at most $d^c$ for some fixed $c>0$ and all large $d$.
	At some degree $n\le d^c$ the dimension is therefore at least $d-c\log_2 d\ge n^{1/(2c)}$.

	\subsection{Second preimages}
	\label{sec:second-decision}

	Suppose that some preimages of a target are already known.
	We ask whether there are any others within the length bound.
	Formally, the input consists of the field, a generating
	pair, a unary bound $\ell$, and a list of $k$ distinct
	nonempty words with a common product.
	The solutions are the bounded preimages of this product
	that do not occur in the list.
	For $k=1$ this is the \emph{bounded second preimage problem}.

	Yato and Seta~\cite[Def.~2.4]{YatoSeta2003} require the
	listed objects to be solutions.
	Here we also allow listed words longer than $\ell$.
	Invalid inputs have no solutions.

	For every positive polynomially bounded $k=k(n)$ computable in polynomial time from $1^n$, decision, search, and counting have the same respective completeness properties as in Proposition~\ref{prop:target-only}.

	We adapt the fixed-list argument of Yato and Seta
	\cite[Thms.~3.3(1), 3.4]{YatoSeta2003}.
	The idea is to add $k$ known accepting witnesses to the
	circuit and supply their images as the given list of words.
	With $T$ as in Section~\ref{subsec:relations}, choose
	$n\coloneq2(T+c)^9$ for a sufficiently large integer $c$.
	This fixes $k$.
	Add to the circuit of that section a witness index $i$
	of $\lceil\log_2(k+1)\rceil$ bits and accept $(i,z)$ if
	and only if
	\[
	(i=0\text{ and }\mathcal C(\omega,z)=1)
	\text{ or }
	(1\le i\le k\text{ and }z=0^{b_R(d)+1}).
	\]
	Since $k$ is polynomially bounded in $n$, the extra tests cost $O(b_R(d)+\log n)$ gates.
	Thus the enlarged circuit has size $O(T\log T+\log n)$ and fits the bound of Theorem~\ref{thm:universality}.

	List the images of the $k$ new witnesses under the
	bijection of Theorem~\ref{thm:universality}.
	The remaining solutions correspond bijectively to the
	original ones in polynomial time in both directions.
	For membership, check also that the word is absent from
	the list.

	In fact, $n$ determines the pair and the bound.
	By the proof of Theorem~\ref{thm:universality}, the target
	differs from $I$ and every bounded preimage has length
	$\ell$.
	In particular, the listed words are all shortest, a
	property we shall use in the next subsection.

	\subsection{Uniqueness of a shortest representative}

	The second preimage problem also allows us to test whether
	a given word is the unique shortest representative of its
	product. The hardness persists even when the word is
	known to be shortest.

	\begin{corollary}\label{cor:unique-shortest}
		Fix a prime $p$.
		Given a field $\F_{p^n}$, a generating pair of $\SL(\F_{p^n})$, and a nonempty word $u$, deciding whether $u$ is the unique shortest nonempty representative of $h(u)$ is $\coNP$-complete.
	\end{corollary}

	\begin{proof}
		We prove the more general assertion for lists of
		$k=k(n)$ words as in Section~\ref{sec:second-decision},
		under polynomial-time many-one reductions.
		We ask whether $k$ distinct nonempty words of equal
		length and common product are precisely the shortest
		nonempty representatives of that product.
		We can reject invalid lists in polynomial time.
		A valid list fails precisely when there is another
		nonempty word with the same product of length at most
		the common length.
		Thus its failure is the decision problem of
		Section~\ref{sec:second-decision}, with this length as
		the bound.

		Hardness holds even when the listed words are shortest,
		their product differs from $I$, and $n$ determines the
		field and the pair.
		The construction in Section~\ref{sec:second-decision}
		has these properties and uses the common length as bound.
	\end{proof}

\section{Additional observations and open problems}
\label{sec:future}

We conclude with several directions that arose during this work
but lie beyond the scope of the present paper.
We indicate the ideas behind some further observations and
identify open problems.
Since we do not give complete proofs of the additional claims,
they should be regarded as tentative rather than established
results.

First, in Theorem~\ref{thm:universality} we can reduce the
field degree for circuits of size at most $s$ from
$s^{8+o(1)}$ to $s^{4+o(1)}$ by choosing the trace of the
second generator at random.
With high probability, the chosen trace works for all these
circuits simultaneously, since the roots of the polynomials
detecting unintended preimages occupy a negligible fraction
of the field.
It remains open whether this degree can be attained
deterministically in polynomial time.

If we also prescribe the letter counts as in
Section~\ref{subsec:compose-bijections}, random specialization
gives $n=s^{1+o(1)}$ for circuits of size $s$.
The positions of the few copies of the first generator $P$
then determine the whole word, leaving far fewer candidates.
We did not pursue the question of whether a randomized
polynomial-time construction at this degree can work with
high probability for all circuits of size at most $s$
simultaneously, with no restriction on candidate words
other than $1\le |w|\le\ell$.

For comparison, the lower bound $\Omega(s\log s)$ in
Proposition~\ref{prop:universal-lower} applies, for fixed $p$,
to both the field degree and the word length bound.
In our affine encoding, distinct Boolean functions accepting
the all-zero input require distinct targets and hence distinct
bounded preimages on that input.
It would be interesting to know whether a deterministic
polynomial-time construction using a single injective affine
map for all circuits of size at most $s$ can achieve both
$n=O(s\log s)$ and $\ell=O(s\log s)$.

The admissibility hypothesis can also be relaxed.
For odd $p$ and any fixed $c>0$, we can omit the admissibility
hypothesis in the deterministic construction of
Theorem~\ref{thm:universality} for all sufficiently large $n$
having a divisor $j$ with $j^2p^j\ge n^3$ and $p^j\le n^c$.
With a modified encoding, the square values needed to
normalize the first generator occur on a translate of
$\F_{p^j}$ small enough to search in polynomial
time~\manycite{{Lenstra91}{Thm.~(3.1)},{Katz89}{Thm.~2}}.
For $p\equiv3\pmod4$, we do not know whether the conclusion
of Theorem~\ref{thm:universality} holds deterministically
for every sufficiently large odd degree.

Turning to shortest preimages, for each fixed $\varepsilon>0$
it is $\NP$-hard to approximate the directed distance from
$I$ to $C\ne I$ with additive error $n^{1/2-\varepsilon}$
or from above within a factor $1+n^{-\varepsilon}$,
even when $n$ determines the generating pair.
A variant of the reduction of Corollary~\ref{cor:bounded-preimage}
extends the letter-count argument to words slightly longer
than $\ell$, forcing a gap between the distances for
satisfiable and unsatisfiable circuits.
For fixed $p$, it remains open whether approximation from
above within some constant factor $c>1$ is $\NP$-hard
when the generating pair is part of the input.

Finally, by Corollary~\ref{cor:unique-shortest}, deciding
whether a given nonempty word is the unique shortest
nonempty representative of its product is $\coNP$-complete.
For fixed $p$, the precise complexity of deciding whether
a target $C\ne I$ has a unique shortest preimage remains
open when only the field, the generating pair, and $C$
are given.

	\appendix

	\section{The structured polynomial pairs}
	\label{app:polynomial-encoding}

	We prove Lemma~\ref{lem:param}.
	First we express the gate equations by conditions on the coefficients of one polynomial $W$.
	We then arrange these tests in the polynomials of Section~\ref{sec:poly}, leaving room for the blocks needed in Appendix~\ref{app:exponent-arguments}.

	\subsection{Local coefficient tests}
	\label{app:local-coefficients}

	\begin{lemma}\label{lem:local-coefficients}
		For the gate equations of Section~\ref{sec:gate}, we can construct, in polynomial time, a set of conditions on a polynomial $W\in\F_p[S]$ of degree less than $w$, as follows.
		\begin{enumerate}
			\item For $p=2$, we have $w=2w_*$ for a positive integer $w_*$.
			The conditions are affine equations in the coefficients of $W$ and the requirements $W_iW_{i+w_*}=0$ for all $i<w_*$.
			\item For odd $p$, the condition is that $U_0\coloneq(1+F_0)W+X_0$ be binary with support disjoint from that of $E_0$, for prescribed polynomials $F_0,X_0,E_0\in\F_p[S]$.
		\end{enumerate}
		In each case there is a bijection, computable in polynomial time in both directions, between the solutions of the gate equations and the polynomials satisfying these conditions.
	\end{lemma}

	\begin{proof}
		For $p=2$ use the pair construction of Section~\ref{sec:gate}.
		Each variable is recovered from its pair with zero, and all additional entries are determined by the affine equations.
		For odd $p$ use the equations $\sum_{i\in I}\xi_i=c$ on distinct bits obtained there.

		We give the coefficient test also for the families of equations in Appendix~\ref{app:grid}.
		There, each bit $\xi_i$ is replaced by a list of $L$ bits, called a track.
		A family requires
		\[
		\sum_{i\in I}\xi_i(j+\eta_i)=c_j
		\]
		at specified sites $0\le j<L$, with $|\eta_i|<L$ and all indicated entries defined.
		Assume that at any other integer $j$ at most one term is defined.
		For a single circuit take $L\coloneq1$, all offsets zero, and one family per equation.

		Store track $i$ at $a_i,\dotsc,a_i+L-1$ in $W$.
		Take distinct starting positions with $0\le a_i+\eta_i<w$ and $0\le a_i\le w-L$.
		Require distinct differences $a_k-a_i$, including zero, to be at least $10L$ apart and each nonzero difference between tracks of a common family to determine the ordered pair among all tracks.
		For $L=1$, partition the $k$ bits into five classes, one for the original bits (including auxiliaries), one for their complements, and one for the copies at each of the three argument positions.
		Each equation meets each class at most once.
		Take the Erd\H{o}s--Tur\'an Sidon set~\cite[eq.~(1)]{ET41} with terms $10(2qj+(j^2\bmod q))$, where $1\le j<q$ and $q$ is a prime between $9k$ and $18k$, found by trial division.
		Use five runs of $k$ terms, skipping $k$ terms between successive runs.
		Assign each class distinct terms of its own run and take $w\coloneq k^2+\max_i a_i$.
		Then $w=O(k^2)$, and the indices of distinct terms of each equation differ by more than $k^2$.

		Assign the families successive centers $d=2pw+2w,2pw+4w,\dotsc$.
		For each family add $\sum_{i\in I}S^{d-a_i-\eta_i}$ to $F_0$.
		At $d+j$ for each prescribed site set the coefficients of $X_0$ and $E_0$ to $-c_j$ and one, respectively.
		Also set the coefficients of $E_0$ to one outside the tracks in $[0,w)$.
		If needed to make $F_0(1)\ne0$, add one monomial at the next center.
		All unspecified coefficients are zero.
		The terms of $F_0$ are distinct and have degree at least $2pw$, so $F_0$ is binary.
		Let $m_0\coloneq\deg F_0+w$.
		As each prescribed position reads at least one track entry, we have $\supp X_0\subseteq[w,m_0)$, and $E_0$ is binary of degree less than $m_0$.

		The first $w$ coefficients of $U_0$ are those of $W$, forcing bits on the tracks and zeros elsewhere.
		Contributions at center $d$ lie in $[d-w+1,d+w-1]$, so distinct centers do not interfere.
		The term for track $i$ shifts entry $j$ of track $k$ to $d+(a_k-a_i)+j-\eta_i$, within $2L$ of $d+(a_k-a_i)$.
		For $k\ne i$, the $10L$ separation prevents contributions from different differences from meeting, including contributions with zero difference.
		If $a_k-a_i=a_l-a_{i'}\ne0$ and $i\ne i'$, then $a_i-a_{i'}=a_k-a_l$, so uniqueness forces $(i,i')=(k,l)$, a contradiction.
		If $i=i'$, then $k=l$.
		Thus contributions with nonzero difference occur singly.
		The terms with $k=i$ give precisely the indicated sum at each prescribed site and at most one bit elsewhere.
		Thus disjointness imposes exactly the indicated equations.

		Equivalently, require that $W$ and the concatenation of $U_0$ and $U_0+E_0$ in blocks of length $m_0$ be binary.
		Indeed, at each position of $\supp E_0$ the two bits must be zero and one, respectively.
		Shifting the concatenation and appending a disjoint copy of $W$ preserve the test.

		For a single circuit of size $s$ in odd characteristic we have $k=O(s)$ and $m_0=O_p(sk^2)$.
		The exponents in $1+F_0$ differ pairwise by at least $k^2$, by the choice of runs within each family and the spacing $2w$ of the centers between families.
		In characteristic two, the integer $w$ is linear in the circuit size.
	\end{proof}

	\subsection{The normal forms}
	\label{app:polynomial-forms}

	The following are the normal forms required in Lemma~\ref{lem:param}.

	\paragraph{Characteristic two.}
	Let $w\coloneq2w_*$, and let $b_0$ be the least power of two greater than or equal to $2w$.
	We identify block $k$ of a polynomial with the polynomial of degree less than $b_0$ whose coefficients are the $b_0$ consecutive coefficients starting at position $kb_0$.
	Choose an integer $h_0\ge9b_0$, and let $D\coloneq\max\{2(h_0+3w+3),100w+2\}$ and $m_*\coloneq D+w$.
	We require that
	\begin{equation}\label{eq:char2-form}
		\begin{aligned}
			H&=\sum_{i=4}^7 S^{ib_0},\\
			F&=G+H,\\
			X&=J_{m_*}+E+Y.
		\end{aligned}
	\end{equation}
	The first eight blocks of $H$, $G$, $E$, and $Y$ are given by the following table, where the first column of entries applies to each of the blocks $0$ through $3$.
	\begin{equation}\label{eq:char2-blocks}
		\begin{array}{c|ccccc}
			\toprule
			k&0,1,2,3&4&5&6&7\\
			\midrule
			H&0&1&1&1&1\\
			G&1&S^{w_*}&0&1&1\\
			E&0&0&J_w&0&J_w\\
			Y&0&0&0&J_w&0\\
			\bottomrule
		\end{array}
	\end{equation}
	We also require that
	\begin{equation}\label{eq:char2-gap}
		\begin{aligned}
			G(1)&=1,\\
			\deg(G-S^D)&\le h_0,\\
			\deg(E-S^{D/2})&\le h_0,\\
			\deg Y&\le h_0.
		\end{aligned}
	\end{equation}
	Thus the term $S^{D/2}$ in $E$ is isolated.
	In each of the polynomials $F$ and $G$, the only term above degree $h_0$ is $S^D$.

	\paragraph{Odd characteristic.}
	Take $F_0$, $X_0$, and $E_0$ from the proof of Lemma~\ref{lem:local-coefficients}.
	Let $m_0\coloneq\deg F_0+w$.
	Choose powers $u$ and $h$ of $p$ with $u>100m_0$ and $h>1$.
	For a single circuit with $k$ bits, take the least such $u$ and the least power $h$ of $p$ with $hk^2>u+w$.
	Define
	\begin{equation}\label{eq:odd-form}
		\begin{aligned}
			\mathcal A&\coloneq1-S^u,\\
			\mathcal B&\coloneq\mathcal A+F_0,\\
			F&\coloneq-\mathcal A^{1+h},\\
			G&\coloneq\mathcal B^{1+h},\\
			D&\coloneq(1+h)u,\\
			m_*&\coloneq D+w,\\
			X&\coloneq J_w+S^DJ_w+S^{\lfloor u/2\rfloor}.
		\end{aligned}
	\end{equation}
	Let
	\begin{equation}\label{eq:odd-Y}
		Y\coloneq(1+F_0(S^h))(X_0+S^uJ_w)+S^{hu}(J_{m_0}-E_0-X_0).
	\end{equation}
	Require that the shifts $hj$ for $j\in\supp\mathcal B$ differ pairwise by more than $u+w$.
	For a single circuit this follows from the choice of $h$, the spacing in the proof of Lemma~\ref{lem:local-coefficients}, and $u>100m_0$.

	\subsection{Combining the tests}
	\label{app:structured-proof}

	\begin{proof}[Proof of Lemma~\ref{lem:param}]
		Take the conditions of Lemma~\ref{lem:local-coefficients}.
		By~\eqref{eq:pq}, it suffices to choose the four polynomials in the prescribed normal form so that $A=X+FW$ and $B=Y+GW$ are binary with disjoint supports precisely when $W$ satisfies these conditions.

		\emph{Characteristic two.}
		By Section~\ref{subsec:construction-requirements}, we may replace $A$ by $J_{m_*}+A+B$ in the disjointness test.
		By~\eqref{eq:char2-form}, we have
		\begin{equation}\label{eq:binary}
			\begin{aligned}
				J_{m_*}+A+B&=E+HW,\\
				B&=Y+GW.
			\end{aligned}
		\end{equation}
		By~\eqref{eq:char2-blocks}, block $4$ of this pair is $(W,S^{w_*}W)$, imposing~\eqref{eq:pairs-at-once}.
		In each of the other seven initial blocks one entry is zero or the two entries are complements on $[0,w)$ and zero elsewhere.

		Number the $a$ affine equations from $1$ to $a$.
		For the equation $\sum_{i\in I}W_i=c$ numbered $\nu$, take as block $7+\nu$ of the tuple $(H,G,E,Y)$ the tuple
		\[
		\left(0,\sum_{i\in I}S^{w-1-i},S^{w-1},cS^{w-1}\right).
		\]
		This is the affine test of Section~\ref{sec:gate} at offset $w-1$.
		No product crosses a block boundary, since $2w-2<b_0$ and $w+w_*\le b_0$.

		Take $h_0\coloneq(9+a)b_0$ in the definitions of $D$ and $m_*$ in Appendix~\ref{app:polynomial-forms}.
		Add $S^D$ to $G$, and add $S^{h_0}$ if necessary to have $G(1)=1$.
		Add $S^{D/2}$ to $E$.
		Let all unspecified coefficients be zero.
		The products of $W$ with the new terms of $G$ are supported where $E+HW$ vanishes, and $B$ vanishes at $D/2$.
		Thus~\eqref{eq:char2-gap} holds without imposing further conditions on $W$.

		Since $b_0$ is a power of two, we have $H=S^{4b_0}(1+S)^{3b_0}$.
		The polynomial $G$ takes the value one at both roots of $H$.
		Consequently $F=G+H$ and $G$ are relatively prime.
		Both have degree $D$ and constant coefficient one, so $R$ has a nonzero root in the algebraic closure.

		\emph{Odd characteristic.}
		The only root of $\mathcal A$ is one, and $\mathcal B(1)=F_0(1)\ne0$.
		Thus the polynomials $F$ and $G$ are relatively prime and have the same degree $D$.
		Their constant coefficients are $-1$ and $1$, respectively.
		We have $R(1)=0$, and $-R=(\mathcal A/\mathcal B)^{1+h}$ is a square since $h$ is odd.

		By Frobenius, we have $G=\mathcal B(S)\mathcal B(S^h)$.
		Thus by~\eqref{eq:odd-Y}, the polynomial $B=Y+GW$ consists of disjoint blocks of length $u+w$ at the shifts $hj$.
		Those for $j\ne u$ and the one for $j=u$ are, respectively,
		\[
		\begin{aligned}
			&U_0+S^u(J_w-W),\\
			&J_{m_0}-E_0-U_0+S^uW.
		\end{aligned}
		\]
		At each position of $\supp E_0$ the two coefficients are opposites.
		Elsewhere below $m_0$ they are complementary.
		Since the first $w$ coefficients of $U_0$ are those of $W$, by~\eqref{eq:bit-test} the polynomial $B$ is binary precisely under the conditions of Lemma~\ref{lem:local-coefficients}.

		In this case, by~\eqref{eq:odd-form}, the polynomial $A$ has blocks $J_w-W$, $W$, $W$, and $J_w-W$ at $0,u,hu,D$, respectively.
		The corresponding blocks of $B$ are their complements, except for zeros imposed by $E_0$ in the third block.
		The only other term of $A$ is $S^{\lfloor u/2\rfloor}$, where $B$ vanishes since $m_0<u/100$.
		Thus $A$ is binary and the supports are disjoint.

		\emph{The bounds and the inverse map.}
		For $p=2$, we have $b_0=O(w)$ and $h_0=O((a+1)w)$, so $D=O((a+1)w)$.
		For a circuit of size $s$ in odd characteristic, we have $u=O_p(sk^2)$ and $h=O_p(s)$, so $D=O_p(s^2 k^2)=O_p(s^4)$.
		In both cases we have $D>100w$, the degrees of $X$ and $Y$ are less than $m_*$, and all degrees are polynomially bounded in the size of the circuit.
		To recover the gate solution, obtain $W$ by polynomial division in~\eqref{eq:pq} and apply the inverse map of Lemma~\ref{lem:local-coefficients}.
	\end{proof}

	\section{Algebraic rigidity of the structured data}
	\label{app:exponent-arguments}

	We use only the normal forms of the polynomials $F$, $G$, $X$, and $Y$ in Lemma~\ref{lem:param}.
	Recall that $R=F/G$ and $m_*=D+w$.
	Let $m$, $x$, and $T$ be as in~\eqref{eq:dilate}.
	Let $U_x\coloneq F(Z^2)$ and $V_x\coloneq G(Z^2)$.
	Substituting $S=Z^2$ in a B\'ezout identity for $F$ and $G$, we see that the fraction $x=U_x/V_x$ is in lowest terms.

	\subsection{Restricting the integer exponents}
	\label{app:exponents}

	\begin{lemma}\label{lem:odd-binary-multiple}
		\label{app:normal-form-consequences}
		In odd characteristic neither $F$ nor $G$ has a nonzero binary multiple of degree less than $m_*$.
	\end{lemma}
	\begin{proof}
		Assume that $FM$ or $GM$ is binary of degree less than $m_*$.
		Then $\deg M<w$.
		By~\eqref{eq:odd-form}, the intervals of length $w$ starting at $0$ and $u$ contain the coefficients of $-M$ and $M$, respectively, in $FM$, and those of $M$ and $-M$ in $GM$.
		Each coefficient of $M$ and its negative are bits.
		Thus $M=0$.
	\end{proof}

	\begin{proof}[Proof of Lemma~\ref{lem:exponents}]
		By~\eqref{eq:collapse}, it suffices to show that the exponents belong to $\{0,1,2\}$.
		Fix an integer solution of~\eqref{eq:identity}.
		Let $a\coloneq\min_j t_j$ and $b\coloneq\max_j t_j$.
		Since $T_0=X+R(J_{m_*}-X-Y)+R^2Y$, applying Lemma~\ref{lem:power-separation} to the difference of the two sides of~\eqref{eq:identity}, we obtain
		\begin{equation}\label{eq:extremes}
			\begin{aligned}
				a<0&\Longrightarrow F\mid\sum_{t_j=a} S^j,\\
				b>2&\Longrightarrow G\mid\sum_{t_j=b} S^j.
			\end{aligned}
		\end{equation}
		Both indicators are nonzero binary polynomials of degree less than $m_*$.
		For odd $p$, the assertion follows from Lemma~\ref{lem:odd-binary-multiple}.

		Assume that $p=2$.
		We use the first eight blocks to relate the lowest bit of one exponent to the second bit of another.
		Recall that $H=F+G$ and $E=J_{m_*}+X+Y$.
		Let $h\coloneq H/G$.
		Then $R=1+h$ and
		\begin{equation}\label{eq:binarytarget}
			T_0=J_{m_*}+hE+h^2Y.
		\end{equation}
		By~\eqref{eq:char2-blocks}, the polynomial $H$ is $S^{4b_0}$ times the first four blocks of $G$.
		Thus $h\equiv S^{4b_0}\pmod{S^{8b_0}}$.
		For each integer $t$, let $e(t)$ and $f(t)$ be the bits such that $t\equiv e(t)+2f(t)\pmod4$.
		By Formichella and Straub's extension of Lucas's congruence to all integers~\cite[Thm.~6.2]{FS}, the coefficients of $h$ and $h^2$ in the binomial expansion are $e(t)$ and $f(t)$ modulo two, respectively, so in $\F_2[[S]]$ we have $(1+h)^t\equiv1+e(t)h+f(t)h^2\pmod{h^3}$.

		Subtract $J_{m_*}$ from both sides of~\eqref{eq:identity} and divide by $h$.
		The error in the expansion belongs to the ideal $(h^2)=(S^{8b_0})$ since $h$ has order $4b_0$ at zero.
		The first six blocks of $Y$ vanish, and thus $hY\equiv0\pmod{S^{8b_0}}$.
		By~\eqref{eq:binarytarget}, we have
		\[
		\sum_{j<m_*} S^j\bigl(e(t_j)+S^{4b_0}f(t_j)\bigr)\equiv E\pmod{S^{8b_0}}.
		\]
		Comparing the coefficients at offset $i$ of block $k+4$, we obtain
		\begin{equation}\label{eq:digits}
			e(t_{(k+4)b_0+i})+f(t_{kb_0+i})=k\bmod 2
		\end{equation}
		for all $0\le k<4$ and $0\le i<w$.

		If $a<0$ or $b>2$, the corresponding indicator in~\eqref{eq:extremes} is $FM$ or $GM$, respectively, for some nonzero $M$ of degree less than $w$.
		Let $i$ be the least index of a nonzero coefficient of $M$.
		By~\eqref{eq:char2-form} and~\eqref{eq:char2-blocks}, the indicator has coefficient one at offset $i$ in blocks $0,1,4,5$ or $2,3,6,7$, respectively, since $S^{w_*}M$ contributes nothing at this offset.
		Thus for $k=0,1$ or $k=2,3$ the left side of~\eqref{eq:digits} has the same value $e(a)+f(a)$ or $e(b)+f(b)$, respectively, a contradiction.
	\end{proof}

	\subsection{Uniqueness of the inserted exponents}
	\label{app:interleaving}

	\begin{proof}[Completion of the proof of Lemma~\ref{lem:interleaved}]
		Fix a word as in Lemma~\ref{lem:interleaved}.
		Recall that $t_j=i_j-j$ and that $t_{2j}\in\{0,1,2\}$ for all $j<m_*$.
		By monotonicity of the prefix counts, we have $t_{2j+1}\ge t_{2j}-1$ for all $j<m_*$, and $t_{2j+1}\le t_{2j+2}+1$ whenever $j+1<m_*$.
		As $i_{m-1}\le m$, we have $t_{m-1}\le1$.
		Thus $-1\le t_{2j+1}\le3$ for all $j<m_*$.
		Taking the odd part of the translation identity, dividing by $Z$, and writing $S$ for $Z^2$, we obtain
		\[
		\sum_{j<m_*} S^j(R^{t_{2j+1}}-R)=0.
		\]

		If $\min_j t_{2j+1}<1$ or $\max_j t_{2j+1}>1$, Lemma~\ref{lem:power-separation} makes the corresponding indicator divisible by $F$ or $G$, respectively.
		For odd $p$ both possibilities are excluded by Lemma~\ref{lem:odd-binary-multiple}.

		For $p=2$, repeat the calculation of~\eqref{eq:digits} with $E=J_{m_*}$ and $Y=0$, since the target is now $RJ_{m_*}$.
		The right side is always one.
		If $-1$ or $3$ occurs, its indicator is $FM$ or $GM$, respectively, with $0\ne M$ of degree less than $w$.
		At the least nonzero index of $M$, the exponent thus occurs in blocks $0,4$ or $2,6$, respectively.
		This is impossible, since $e(-1)+f(-1)=e(3)+f(3)=0$ in $\F_2$.
		For the remaining exponents the identity reduces to $P_0=RP_2$, where $P_i$ indicates the positions with $t_{2j+1}=i$.
		Thus $P_0=FJ$ and $P_2=GJ$ for some $J$ of degree less than $w$.
		Their common block zero is $J$, so disjointness gives $J=0$.
		Thus $t_{2j+1}=1$ throughout.
		The inverse of the prefix-count construction reads off the even-indexed exponents.
	\end{proof}

	\subsection{Triangular specialization points}
	\label{app:coarse-rigidity}

	The degree of a rational function is the maximum of the degrees of its numerator and denominator in lowest terms.
	A solution of $\psi^N=v$ in the algebraic closure of $\F_p$ is \emph{retained} if it is neither a zero nor a pole of any of the functions $Z$, $x$, $x-1$, $\psi$, $\psi-1$, $v$, and $v-1$, and is not a pole of $T$.

	\begin{lemma}\label{lem:retained-points}
		We have $4D\le\deg\psi\le4D+1$.
		For each positive power $N$ of $p$, there are at least $N\deg\psi-8m$ distinct retained points.
	\end{lemma}
	\begin{proof}
		Recall that $x=U_x/V_x$ in lowest terms, with numerator and denominator of degree $2D<m$ and nonzero constant terms.
		By~\eqref{eq:sv}, we have $\deg \psi,\deg v\le4D+1\le2m$.
		The numerator of
		\[
		\psi=\frac{U_x(ZV_x-U_x)}{ZV_x(U_x-V_x)}
		\]
		has degree $4D+1$, at least that of the denominator.
		The factor $U_x$ is relatively prime to the denominator. Also $ZV_x-U_x$ is relatively prime to $ZV_x$, and its greatest common divisor with $U_x-V_x$ divides $(Z-1)V_x$, hence divides $Z-1$.
		Thus cancellation reduces the degree by at most one, so the reduced numerator has degree $\deg\psi\ge4D>200m/101$.
		By~\eqref{eq:dilate}, the polynomial $V_x^2T$ has degree at most $3m$.

		Write $f\coloneq \psi^N/v=A/B$ in lowest terms.
		Then $\deg f\ge N\deg\psi-\deg v\ge N\deg\psi-2m$.
		We have $v'\ne0$.
		Indeed, for odd $p$ we have $x(\infty)=-1$, so $v$ has a simple zero at infinity.
		For $p=2$ we have $x'=0$ and $v'=-x(x-1)/(Z-x)^2$.
		Since $p\mid N$, we have $f'\ne0$.

		By the Mason--Stothers theorem~\cite[Thm.~1.1]{Jeong} applied to $(A-B)+B=A$, the polynomial $AB(A-B)$ has at least $\deg f+1$ distinct zeros.
		Discard zero and the points where $x$ takes one of the values $0,1,\infty,Z$ or satisfies $x^2=Z$.
		By~\eqref{eq:sv}, this removes every zero or pole of $\psi$ and $v$ and every point where either is one.
		It also removes all possible poles of $T$.
		Thus all remaining zeros are retained.
		Since $\deg x=2D$, we discard at most $1+6D+(2D+1)+(4D+1)<6m$ points, leaving at least
		\begin{equation}\label{eq:retained-root-count}
			\deg f+1-6m\ge N\deg\psi-8m.\qedhere
		\end{equation}
	\end{proof}

	\section{The proof of block forcing}
	\label{app:block-forcing}

	We use the notation of Section~\ref{subsec:forcing-blocks}.
	In particular, the position $k_j$ counts the copies of $Q$ preceding occurrence $j$ of $P$, numbered from zero.

	\subsection{Triangular specializations and eigenbasis coordinates}
	\label{app:forcing-counts}

	\subsubsection{Specializations with a common eigenvector}

	Fix a retained point of Lemma~\ref{lem:retained-points}.
	At this point $\psi^N=v$.
	By~\eqref{eq:sv}, we have
	\[
	\begin{aligned}
		-\psi\frac{v-1}{\psi-1}&=x,\\
		\frac{(v-1)^2\psi}{v(\psi-1)^2}&=Z.
	\end{aligned}
	\]
	Choose $a$ with $a^2=1/\psi$, and let $t\coloneq a+a^{-1}$.
	For the matrix $Q_*\coloneq\left(\begin{smallmatrix}a&0\\1&a^{-1}\end{smallmatrix}\right)$, the lower left entry of $Q_*^N=cQ_*+dI$ is
	\[
	c=a^{N-1}\sum_{j=0}^{N-1}\psi^j=a^{N-1}\frac{v-1}{\psi-1}.
	\]
	Thus $c^2=Z$, and the lower left entry of $Q_*PQ_*^N$ is $xa^N+c/a=0$.
	Since $c(x-1)\ne0$, the latter condition determines the upper left entry of $Q$ uniquely, by~\eqref{eq:physical}.
	Thus $Q=Q_*$ and $w_0=0$.
	We obtain at least $N\deg\psi-8m$ distinct values of $Z$, independently of the choice of $a$ at each point.

	\subsubsection{Eigenbasis coordinates}

	Fix an eigenvalue $\lambda$ of $Q$ and an eigenbasis of $Q$ over $\F_p(\lambda)$.
	Neither eigenline of $P$ is fixed by $Q$.
	Thus, by rescaling the basis vectors, we may assume that $(1,1)^{\mathsf T}$ spans the $x$-eigenline of $P$.
	Recall that $\tau=\lambda^2$, $\nu=\tau^N$, and $H_z=\operatorname{diag}(z,1)$.
	Let $V\coloneq Q^N$.
	In projective coordinates, we have
	\begin{equation}\label{eq:independent}
		\begin{aligned}
			Q&=H_\tau,\\
			V&=H_\nu,\\
			Z&=\frac{(\nu-1)^2\tau}{\nu(\tau-1)^2},\\
			P&=I+(x-1)\begin{pmatrix}\alpha&1-\alpha\\ \alpha&1-\alpha\end{pmatrix},\\
			\alpha&=\frac{x-(x-1)\tau-\tau\nu}{(x-1)(\tau-1)(\nu-1)}.
		\end{aligned}
	\end{equation}
	Indeed, the expression for $Z$ is~\eqref{eq:block-Z}.
	The two row sums of $B=QPV$ are equal since $B$ fixes the same line.
	Solving for $\alpha$ gives the displayed value and the common row sum $\tau(1-\nu)/(\tau-1)$.

	For $\nu=\tau^N$, the function $x$ is a unit at $\tau=\infty$, and
	\[
	(x-1)\alpha=\frac{x-(x-1)\tau-\tau\nu}{(\tau-1)(\nu-1)}
	\]
	is bounded there.
	Thus the entries of $P$ are bounded and $\det P=x$ is a unit, as required in Lemma~\ref{lem:block-counts}.

	\subsection{Coarse localization and lifting}
	\label{app:forcing-coarse}

	\begin{proof}[Proof of Lemma~\ref{lem:coarse-lift}]
		Fix a word $w$ attaining the projective target, with the letter counts of Lemma~\ref{lem:block-counts}.

		\begin{claim}\label{clm:prefix-bounds}
			The positions $k_j$ admit the decompositions with the bounds in Lemma~\ref{lem:coarse-lift}.
		\end{claim}
		\begin{proof}[Proof of Claim~\ref{clm:prefix-bounds}]
			\emph{Two identities at the triangular points.}
			Use the prefix sums $S_P(x,r)$ and $S_Q(x,r)$ of Section~\ref{subsec:weighted-sum} for the letters $P$ and $Q$, respectively.
			By Fox's fundamental formula~\cite[eq.~(2.3)]{Fox}, we have
			\[
			(x-1)S_P(x,r)+(r-1)S_Q(x,r)=x^{a_P}r^{a_Q}-1.
			\]

			At a retained point $Q$ is lower triangular with diagonal $(a,a^{-1})$ and $\psi=a^{-2}$.
			Interchange the two coordinates.
			The letters act by $[x^{-1},0]$ and $[\psi,a^{-1}]$, and the target is diagonal.
			Thus $S_Q(x^{-1},\psi)=0$ by~\eqref{eq:weighted-sum}.

			For the other identity, conjugate by $H_{w_0}$ before specializing.
			Indeed,
			\[
			\begin{aligned}
				H_{w_0}^{-1}QH_{w_0}&=\begin{pmatrix}a&1\\w_0&t-a\end{pmatrix},\\
				\frac{z_0T}{w_0}&=\frac{c(x-1)d}{x}T.
			\end{aligned}
			\]
			Both are regular at the retained point.
			There the letters act by $[x,0]$ and $[\psi^{-1},a]$, so
			\[
			S_Q(x,\psi^{-1})=\frac{c(x-1)d}{ax}T=(1-Z)T,
			\]
			where the last equality follows from $x(ca+d)+c/a=0$ and~\eqref{eq:sv}.
			Substitution in Fox's formula gives
			\begin{equation}\label{eq:twosums}
				\begin{aligned}
					(1-x^{-1})\sum_{j<2m}x^{-j}\psi^{k_j}&=1-Z^{-m},\\
					(x-1)\sum_{j<2m}x^j \psi^{-k_j}&=(1-\psi^{-1})(1-Z)T-1+Z^m.
				\end{aligned}
			\end{equation}

			\emph{Interpolation modulo $N+1$.}
			At the retained points, $\psi^{N+1}=x^2/Z$ by~\eqref{eq:sv}.
			Among the residues of $0,1$ and the $2m$ numbers $k_j$ modulo $N+1$, the largest cyclic gap has length $g\ge (N+1)/(2m+2)>11m/10$.
			Lift the complementary arc to an interval of length $N+1-g$ containing $0,1$, and write
			\[
			k_j=(N+1)r_j+e_j.
			\]
			Since $0\le k_j\le(N+1)m$ and the interval contains zero and has length less than $N+1$, we have $0\le r_j\le m$. The ordering of the $k_j$ and the same interval length give $r_j\le r_{j+1}$.
			Let $q_j\coloneq2r_j-j$. At the retained points, the two identities~\eqref{eq:twosums} become
			\begin{equation}\label{eq:coarse-Nplus1}
				\begin{aligned}
					(1-x^{-1})\sum_{j<2m}x^{q_j}Z^{-r_j}\psi^{e_j}&=1-Z^{-m},\\
					(x-1)\sum_{j<2m}x^{-q_j}Z^{r_j}\psi^{-e_j}
					&=(1-\psi^{-1})(1-Z)T-1+Z^m.
				\end{aligned}
			\end{equation}
			The range of the integers $q_j$, together with zero, has width at most $2m$: for $i\le j$ the difference $q_j-q_i=2(r_j-r_i)-(j-i)$ is between $-2m$ and $2m$, and the same bounds hold for each $q_j$.

			Recall that $\deg x=2D<m$.
			Use the pole bounds following Lemma~\ref{lem:power-separation}.
			In~\eqref{eq:coarse-Nplus1} the powers of $Z$ have width at most $m$ and those of $x$ have widths at most $2m+1$ and $2m+2$, respectively, since $T=xJ_m(Z)+(1-x)(X(Z^2)-xY(Z^2))$.
			Thus in either identity the coefficients of the powers of $\psi$ have common pole bounds of total at most
			\[
			(2m+2)\deg x+m\le 2m^2+3m.
			\]
			The powers of $\psi$ have width at most $N+1-g$.
			Since $\deg\psi>200m/101$ by the proof of Lemma~\ref{lem:retained-points}, $m>100$, and $g>11m/10$, we have
			\[
			(N+1-g)\deg\psi+2m^2+3m<N\deg\psi-8m.
			\]
			By~\eqref{eq:retained-root-count}, both identities hold in $\F_p(Z)$.

			\emph{Gaps between exponents.}
			Suppose there is a gap greater than $11m/10$ between successive representatives $e_j$, including $0$ and $1$.
			Since $(11m/10)\deg\psi>2m^2+3m$, the sums on either side vanish separately in both identities by Lemma~\ref{lem:power-separation}.
			The part separated from $0$ and $1$ gives a nonempty set $J$ of indices with
			\[
			\begin{aligned}
				\sum_{j\in J} x^{q_j}Z^{-r_j}\psi^{e_j}&=0,\\
				\sum_{j\in J} x^{-q_j}Z^{r_j}\psi^{-e_j}&=0.
			\end{aligned}
			\]
			As in Lemma~\ref{lem:reciprocal-gap}, work in the ring $\F_p[z]/(H_0)$.
			Let $\Sigma_J(z)\coloneq\sum_{j\in J}z^j$ and substitute $Z=z^2$.
			Coprimality implies $G(z^4)$ is a unit, and $x=z$. Both $z$ and $z-1$ are units, so the denominators in~\eqref{eq:sv} are units and $\psi=v=1$.
			Since $q_j=2r_j-j$, the sums give $\Sigma_J(1/z)=\Sigma_J(z)=0$ in the quotient ring.
			Consequently $\operatorname{lcm}(H_0,H_0^*)\mid\Sigma_J$, contrary to Lemma~\ref{lem:reciprocal-gap} since $\Sigma_J\ne0$ and $\deg\Sigma_J\le2m-1$.

			There are at most $2m+2$ representatives, including $0$ and $1$.
			Their span is therefore at most
			\begin{equation}\label{eq:residue-span}
				S_e\coloneq\frac{11m}{10}(2m+1).
			\end{equation}
			Set $u_j=r_j+e_j$. Then $k_j=Nr_j+u_j$, and $|u_j|\le m+S_e<3m^2$. This proves Claim~\ref{clm:prefix-bounds}.
		\end{proof}

		\emph{Two independent eigenvalue ratios.}
		Return to the eigenbasis of~\eqref{eq:independent}.
		Recall that $\rho=x\nu(\tau-1)/(1-\nu)$ and $\bar B=H_\tau P H_\nu/\rho$.
		In the original coordinates, the linear combination in~\eqref{eq:lifted-target} of $I$, $P$, and the normalized block $B/(-x/c)$ is $\left(\begin{smallmatrix}Z^m&z_0T\\0&1\end{smallmatrix}\right)$.
		In the eigenbasis the original matrix $Q$ satisfies $Q=\lambda^{-1}H_\tau$ and $Q^N=\lambda^{-N}H_\nu$, where $\lambda$ and $\lambda^{-1}$ are its eigenvalues, $\tau=\lambda^2$, and $\nu=\lambda^{2N}$.
		Since $c(\lambda-\lambda^{-1})=\lambda^N-\lambda^{-N}$, we have $\lambda^{-(N+1)}\rho=-x/c$.
		Thus normalizing the block commutes with the change of basis.

		By Claim~\ref{clm:prefix-bounds}, moving the diagonal factors to the right gives the word matrix projectively as the specialization of~\eqref{eq:lifted-word} at $\nu=\tau^N$.
		It remains to prove that $\mathcal W$ and $\mathcal T$ are projectively equal for independent $\tau$ and $\nu$.

		Here we bound degrees in $\tau$ alone.
		A rational function or matrix over $\F_p(\nu)$ has \emph{height at most $d$} if it admits a common denominator and numerators of $\tau$-degree at most $d$.
		Height bounds add under sums and products and are preserved under reciprocation of a nonzero scalar.
		By~\eqref{eq:independent}, the height of $Z$ is at most two.
		Homogenizing the numerator and denominator of $x$ gives height at most $2m$ for $x$.
		Clearing the additional factor $\tau-1$ gives height at most $2m+1$ for $P$.
		The height of $H_{\tau^u\nu^r}$ is at most $|u|$.
		Instead of bounding each conjugation separately, telescope them:
		\[
		\begin{split}
			\mathcal W={}&H_{\tau^{u_0}\nu^{r_0}}P
			H_{\tau^{u_1-u_0}\nu^{r_1-r_0}}P\\
			&\dotsm P H_{\tau^{m-u_{2m-1}}\nu^{m-r_{2m-1}}}.
		\end{split}
		\]
		Adjoin endpoints $(r_{-1},u_{-1})=(0,0)$ and $(r_{2m},u_{2m})=(m,m)$, so both added displacements $e=u-r$ are zero. The $r_j$ remain nondecreasing. Whenever two consecutive $r_j$ are equal, the ordering of the $k_j$ gives $u_j\ge u_{j-1}$, including the endpoints.
		Thus a negative change in $u_j$ requires a positive change in $r_j$. There are at most $m$ such changes, and the magnitude of each is at most the displacement span $S_e$ in~\eqref{eq:residue-span}.
		The sum of all changes in $u_j$ is $m$, so
		\[
		\sum_{j=0}^{2m}|u_j-u_{j-1}|\le m+2mS_e.
		\]
		Consequently
		\[
		\operatorname{height}(\mathcal W)
		\le 2m(2m+1)+m+2mS_e
		\le \frac{22}{5}m^3+\frac{31}{5}m^2+3m.
		\]
		Since $\deg(V_x^2T)\le3m$ by the proof of Lemma~\ref{lem:retained-points}, homogenizing $V_x^2T$ and $V_x^2$ gives height at most $10m$ for $T$.
		The heights of $\rho$, $\bar B$, and the coefficient of $P-I$ in~\eqref{eq:lifted-target} are at most $2m+1$, $4m+3$, and $16m+2$, respectively.
		Thus the height of $\mathcal T$ is at most $32m+6$.

		Clear the denominators, including those of the coefficients in $\F_p(\nu)$.
		The cross products testing projective equality belong to $\F_p[\tau,\nu]$ and have $\tau$-degree at most $\frac{22}{5}m^3+\frac{31}{5}m^2+35m+6<5m^3<N$, since $m>100$.
		Thus by Lemma~\ref{lem:power-separation} with $r=\tau^N$, the clearing factors remain nonzero and the vanishing of the cross products after substitution implies their identical vanishing.
		Both matrices are invertible.
		Indeed, each factor in~\eqref{eq:lifted-word} is invertible.
		The two row sums of $\mathcal T$ equal $Z^m$ and its first-column entries differ by one, so $\det\mathcal T=Z^m$.
	\end{proof}

	\subsection{Fine localization}
	\label{app:forcing-fine}

	\subsubsection{The isolated coefficient}
	\label{app:marker-rigidity}

	\begin{proof}[Proof of Lemma~\ref{lem:end-value}]
		Let $L\coloneq xG(Z^2)-F(Z^2)$ and
		\[
		P\coloneq(1-Z^2)\bigl(xJ_m(Z)+(1-x)(X(Z^2)-xY(Z^2))\bigr).
		\]
		By~\eqref{eq:dilate}, substituting $x=F(Z^2)/G(Z^2)$ gives $P=(1-Z^2)T$.
		If the representation in the lemma were possible, clearing denominators and applying Lemma~\ref{lem:power-separation} would give
		\[
		(Z-x)g_1g_2P-x(1-Z^2)(f_1g_2-Z^mf_2g_1)=LQ
		\]
		for a polynomial $Q$ of $Z$-degree at most $m+2+2e-2D=2w+2+2e$, since $\deg_Z P\le m+1$ and $\deg_Z L=2D$.

		Reduce this identity modulo $Z^{2a}$ and let $k\coloneq2\lfloor a/2\rfloor$.
		The remainders of $L$ and $P-Z^k(1-Z^2)(1-x)$ have $Z$-degrees at most $2b$ and $2b+2$, respectively.
		Indeed, for $p=2$ use~\eqref{eq:char2-gap}, $X=J_{m_*}+E+Y$, and $(1-Z^2)J_{m_*}(Z^2)=1-Z^m$.
		For odd $p$, the remainders of $F,G,X,Y$ modulo $S^u$ are $-1,1+F_0,J_w+S^{\lfloor u/2\rfloor},X_0$, respectively, since each positive shift in~\eqref{eq:odd-Y} exceeds $u+w$.
		In both cases $(1-Z^2)J_m(Z)=(1+Z)(1-Z^m)$ and $m\ge2a$.

		Thus, apart from $Z^k(Z-x)g_1g_2(1-Z^2)(1-x)$, the remainders have degree at most $2b+2w+2+2e<k$.
		This exceptional summand is nonzero and has all its exponents between $k$ and $k+3+2e<2a$, a contradiction.
	\end{proof}

	\subsubsection{Proof of fine localization}

	\begin{proof}[Proof of Lemma~\ref{lem:fine-position}]
		Recall that $e_j=u_j-r_j$, so that $k_j=(N+1)r_j+e_j$.
		To distinguish the displacements $e_j$, let $\tau\coloneq1/\pi$ and $\nu\coloneq\pi/\zeta$ for independent variables $\pi$ and $\zeta$.
		Then $Z=\zeta(1-\pi/\zeta)^2/(1-\pi)^2$.
		Call a rational function \emph{integral} if it is regular at $\pi=0$, and reduce there.
		We use $Z$ and $x$ also for their reductions $\zeta$ and $x(\zeta)$, respectively.
		Every nonzero rational function of $Z$ over $\F_p$ has nonzero reduction since $\zeta$ is transcendental.

		Consider the conjugated letters
		\[
		K_j\coloneq H_{\tau^{u_j}\nu^{r_j}}PH_{\tau^{u_j}\nu^{r_j}}^{-1}
		\]
		of~\eqref{eq:lifted-word}.
		Call the basis given by $H_{\tau^k}$ basis $k$.
		In bases $e_j$ and $e_j-1$, the matrix $K_j$ is integral with invertible reductions
		\begin{equation}\label{eq:twoletters}
			\begin{aligned}
				A_b&\coloneq\begin{pmatrix}x&0\\(x-1)Z^b&1\end{pmatrix},\\
				B_b&\coloneq\begin{pmatrix}x&(1-x/Z)Z^{-b}\\0&1\end{pmatrix},
			\end{aligned}
		\end{equation}
		respectively, where $b\coloneq r_j$.
		Indeed, write $P=\left(\begin{smallmatrix}x-\beta&\beta\\x-1-\beta&1+\beta\end{smallmatrix}\right)$.
		Since the row sums of $QPV$ are equal, we have
		\[
		\frac{\beta}{\pi}=\frac{1+\nu(x-1)-\tau\nu x}{(1-\pi)(1-\nu)}
		\longrightarrow 1-x/Z.
		\]
		Thus $P$ reduces to $A_0$, and conjugation in the two bases gives~\eqref{eq:twoletters}.
		The last diagonal factor in~\eqref{eq:lifted-word} reduces to $H_{Z^{-m}}$.

		The reductions of $P$ and $\bar B$ are $A_0$ and $\left(\begin{smallmatrix}1&Z/x-1\\0&Z/x\end{smallmatrix}\right)$, respectively.
		In the coordinate $\phi(y_1,y_2)\coloneq y_1/(y_2-y_1)$, these matrices act by $[x,0]$ and $[Z/x,Z/x-1]$, respectively.
		Thus the target~\eqref{eq:lifted-target} has invertible reduction acting by
		\begin{equation}\label{eq:targetreduction}
			[Z^m,(Z/x-1)T].
		\end{equation}

		In a fixed basis the indices $r_j$ are nondecreasing.
		For equal indices, the displacements $e_j$ are nondecreasing since the $k_j$ are.
		Thus $A_b$ precedes $B_b$ at each index $b$.

		\begin{claim}\label{clm:triangular-products}
			Let $M$ be a nonempty product of the matrices in~\eqref{eq:twoletters}, with nondecreasing indices in $[l,h]$ and all occurrences of $A_b$ preceding those of $B_b$ at each index $b$.
			Let $d\coloneq h-l$.
			The supports in $Z$ of the Laurent polynomial entries of $M$ are contained in the corresponding intervals
			\begin{equation}\label{eq:run-support}
				\begin{pmatrix}
					[0,d]&[-h-1,-l]\\
					[l,h]&[-d-1,0]
				\end{pmatrix}.
			\end{equation}
			After substituting $x=F(Z^2)/G(Z^2)$, both diagonal entries are nonzero.
			If $d<2D$, then $M_{21}\ne0$ if and only if some $A_b$ occurs, and $M_{12}\ne0$ if and only if some $B_b$ occurs.
		\end{claim}

		\begin{proof}[Proof of Claim~\ref{clm:triangular-products}]
			Write $D_b\coloneq\operatorname{diag}(1,Z^b)$, and let $a,c$ count the occurrences of $A_b,B_b$ at index $b$, respectively.
			We have $M=D_l L_l\dotsm L_h D_{h+1}^{-1}$, where
			\[
			L_b=D_b^{-1} A_b^a B_b^c D_{b+1}=
			\begin{pmatrix}
				x^{a+c}& x^a(Z-x)J_c(x)\\
				(x^a-1)x^c&Z+(x^a-1)(Z-x)J_c(x)
			\end{pmatrix}.
			\]
			Work over $\F_p(x)$.
			In each $L_b$ the first column is constant in $Z$ and the second has degree at most one.
			Thus the columns of $L_l\dotsm L_h$ have degrees at most $d$ and $d+1$, respectively, giving~\eqref{eq:run-support}.

			In every $L_b$ the bottom right entry has degree one, as seen at $x=1$.
			To test the upper right entry for vanishing, omit initial lower triangular factors, which only scale it.
			If any factors remain, their product has upper right entry of degree equal to their number.
			Indeed, the leading term comes from the upper right entry of the first factor and the bottom right entries of the rest.
			Similarly, omit terminal upper triangular factors to test the lower left entry.
			If any factors remain, the unique term of highest degree uses the bottom right entry of each factor except the last, where it uses the lower left entry.

			At $x=1$, the matrix $M$ is upper unitriangular.
			For $p=2$, we have $x(1)=1$.
			For odd $p$, the polynomial $F(Z^2)-G(Z^2)$ has degree $2D$ and nonzero constant term, and is relatively prime to $G(Z^2)$.
			Thus also in this case there is a nonzero value of $Z$ for which $x(Z)=1$.
			It follows that both diagonal entries are nonzero as rational functions after substitution.

			The polynomial $Z^{-l}M_{21}$ has $Z$-degree at most $d$.
			The polynomial $Z^{h+1}M_{12}$ has $Z$-degree at most $d+1$.
			Since the product is lower triangular at $x=Z$, the latter polynomial is divisible by $Z-x$.
			Its quotient has $Z$-degree at most $d$, a distinction needed when $d=2D-1$.
			Since $x(Z)\ne Z$ and $\deg G(Z^2)=2D$, the assertion for $d<2D$ follows from Lemma~\ref{lem:power-separation}.
		\end{proof}

		\emph{The changes of basis.}
		Start in basis zero.
		At the factor $K_j$, keep the current basis if its index belongs to $\{e_j-1,e_j\}$.
		Otherwise, change to the nearer of these two indices.
		Return to basis zero at the end if necessary.
		If there are no changes, the assertion follows.

		Assume that there are $r>0$ changes, of signed sizes $\delta_1,\dotsc,\delta_r$. Since they sum to zero, $r\ge2$.
		Writing $U_i$ for the product in the $i$-th basis between changes, we obtain
		\[
		U_0H_{\tau^{\delta_1}}U_1\dotsm H_{\tau^{\delta_r}}U_rH_{(\tau\nu)^m}.
		\]
		Each reduction $\bar U_i$ is invertible.
		Only $U_0$ and $U_r$ may be empty.
		Set $V_i\coloneq U_i$ for $1\le i<r$ and
		\[
		V_r\coloneq U_rH_{(\tau\nu)^m}\mathcal T^{-1}U_0.
		\]
		All $V_i$ have invertible reductions.
		Since the word equals $\mathcal T$ projectively, every cyclic shift of the factors $H_{\tau^{\delta_i}}V_i$ has a scalar matrix as its product.
		Multiply factor $i$ by $\pi^{\max\{\delta_i,0\}}$.
		It now reduces to $E_{j_i j_i}\bar V_i$, where $E_{jj}$ is the matrix unit and $j_i\coloneq1$ for $\delta_i>0$, $j_i\coloneq2$ otherwise.
		Thus each cyclic product of the reductions is scalar of rank at most one, hence zero.

		In each cyclic ordering a shortest contiguous zero product has length two.
		Otherwise, writing $A,C$ for its first and last factors and $B$ for the intervening product, we contradict Frobenius's inequality~\cite[\S~0.4.5(e)]{HJ}, since
		\[
		2=\operatorname{rank}(AB)+\operatorname{rank}(BC)
		\le\operatorname{rank}(B)+\operatorname{rank}(ABC)=1.
		\]

		With indices read cyclically, a zero pair means
		\begin{equation}\label{eq:vanishing}
			(\bar V_i)_{j_i,j_{i+1}}=0.
		\end{equation}
		There are at least two such indices, since each junction is omitted in one cyclic ordering.

		For $1\le i<r$, changes of the same sign select a diagonal entry, which is nonzero by Claim~\ref{clm:triangular-products}.
		A positive change followed by a negative one selects the entry in position $(1,2)$.
		By the choice of the nearer index, the first letter of the intervening product is a $B_b$.
		A negative change followed by a positive one selects position $(2,1)$, and the first letter is an $A_b$.
		In either case, by Claim~\ref{clm:triangular-products}, the interval $[l,h]$ of indices of the intervening product must have width at least $2D$ for the selected entry to vanish.
		These intervals are ordered in $[0,m]$ and their widths sum to at most $m=2(D+w)<4D$.
		Thus there is exactly one internal index $i$ satisfying~\eqref{eq:vanishing}.
		For its interval, we have $l\le2w$ and $h\ge m-2w$.
		All indices in $U_0$ are at most $l$, and those in $U_r$ are at least $h$.

		\emph{The two ends.}
		Thus~\eqref{eq:vanishing} holds also for $i=r$.
		Write $\ell_1,\ell_2$ for the coordinate lines and let $U'\coloneq H_{Z^m}\bar U_rH_{Z^{-m}}$.
		Since $\bar V_r\ell_{j_1}=\ell_{3-j_r}$, we have
		\[
		\bar U_0\ell_{j_1}
		=\overline{\mathcal T}H_{Z^m}\bar U_r^{-1}\ell_{3-j_r}
		=\overline{\mathcal T}(U')^{-1}\ell_{3-j_r}.
		\]
		Conjugation by $H_{Z^m}$ replaces $b$ by $b-m$ in~\eqref{eq:twoletters}.
		Apply~\eqref{eq:run-support} to $\bar U_0$ on $[0,2w]$ and to $U'$ on $[-2w,0]$.
		Thus the two columns of $\bar U_0$ have exponent ranges in $[0,2w]$ and $[-2w-1,0]$, and those of $\operatorname{adj}(U')$ in $[-2w-1,0]$ and $[-1,2w]$, respectively.
		This includes empty products.
		Multiplying each column by a suitable power of $Z$ gives polynomials of degree at most $2w+1$.

		At $(x,Z)=(1,1)$, both end matrices are identities, so the differences of coordinates in the denominators of $\phi$ are $\pm1$.
		Since $2w+1<2D$, by Lemma~\ref{lem:power-separation}, these denominators remain nonzero after substitution.
		Thus both lines have finite $\phi$ coordinates, each a quotient of polynomials of $Z$-degree at most $2w+1$.
		By~\eqref{eq:targetreduction}, we have
		\begin{equation}\label{eq:ends}
			(Z/x-1)T=\phi(\bar U_0\ell_{j_1})-Z^m\phi((U')^{-1}\ell_{3-j_r}).
		\end{equation}
		This contradicts Lemma~\ref{lem:end-value}, since the choice of $D$ in characteristic two gives $e\ge2w+1$ directly, and for odd $p$ the inequalities $a>100b$ and $b\ge w\ge1$ give the same bound.
		Thus there were no changes of basis, and each $e_j$ is zero or one.
	\end{proof}

	\subsection{Departure coordinates}
	\label{app:forcing-parsing}

	\begin{proof}[Proof of Lemma~\ref{lem:departure-basis}]
		The common eigenline of $P$ and $B$ is a $\rho Z$-eigenline of $D'=PB$, by~\eqref{eq:independent}.
		In an eigenbasis beginning with this line, we have $D'=\rho H_Z$ and $P=\left(\begin{smallmatrix}x&b\\0&1\end{smallmatrix}\right)$.
		Since $Q$ and $V$ commute,
		\[
		\operatorname{tr}(D'(C')^{-1})=\operatorname{tr}(PQV)=\operatorname{tr}B=\rho(1+Z/x).
		\]
		As $\operatorname{tr}((C')^{-1})=1+1/x$, the diagonal of $C'$ is $(x,1)$.
		Thus one off-diagonal entry vanishes.
		The first line is not invariant under $C'$, since otherwise $QV=P^{-1}D'(C')^{-1}$ would preserve the line of $(1,1)^{\mathsf T}$ in~\eqref{eq:independent}.
		Hence $C'=\left(\begin{smallmatrix}x&0\\c&1\end{smallmatrix}\right)$.

		Computing $(\operatorname{tr}(QV))^2/\det(QV)$ in the two bases gives
		\[
		\tau\nu+2+(\tau\nu)^{-1}=\frac{(Z+x^2+bc)^2}{Zx^2}.
		\]
		By~\eqref{eq:block-Z}, we have $Z\tau\nu(\tau-1)^2=(\tau\nu-\tau)^2$.
		Thus $\tau$ and $\nu$ are algebraic over $\F_p(Z,\tau\nu)$, so $\tau\nu$ is transcendental over $\F_p(Z)$.
		Consequently $\Xi\coloneq bc$ is transcendental over this field.
		Multiplying the first basis vector by $b$ gives the required basis.
	\end{proof}

	\section{Finite-field specialization and size bounds}
	\label{app:specialization}

	\begin{proof}[Proof of Proposition~\ref{prop:specialization}]
		\emph{The degree bound.}
		We take degrees in $t^2$.
		Write $d/(ct)=L/J$, taking $(L,J)=(d,ct)$ for $p=2$ and $(d/t,c)$ otherwise.
		By the degrees and parities in Section~\ref{subsec:realizing-blocks}, we have $L,J\in\F_p[t^2]$ of degrees at most $N/2$.

		Let $U\coloneq F(Z^2)$ and $V\coloneq G(Z^2)$, where $Z=(t^2-4)^{N-1}$.
		Then $x=U/V$ and $\deg U=\deg V=2D(N-1)<(m-2)N$.
		By~\eqref{eq:dilate}, the function $V^2T$ is a polynomial of degree at most $3mN$.

		Let $A\coloneq-UL-VJ$, $H\coloneq J(U-V)$, and $W\coloneq t^2A(H-A)-H^2$.
		Thus $a/t=A/H$ and $w_0=W/H^2$.
		In the basis given by the columns of $\left(\begin{smallmatrix}t&a\\0&1\end{smallmatrix}\right)$, the matrices $P$ and $Q$ have projective representatives of degree at most $mN$, namely
		\[
		\begin{pmatrix}JU&A\\0&JV\end{pmatrix}
		\text{ and } \begin{pmatrix}0&-1\\t^2&t^2\end{pmatrix}.
		\]
		The target becomes $[Z^m,(z_0T+a(Z^m-1))/t]$.
		Since $z_0/t=WZL/(J^2HU)$, multiplication by $J^2HUV^2$ clears its denominators with degree at most $6mN$, using $\deg W\le2mN$ and $\deg(ZL)\le mN$.

		More precisely, for a word containing $a_P$ copies of $P$ and $a_Q$ copies of $Q$, the cross products testing projective equality have degree at most
		\begin{equation}\label{eq:composition-budget}
			(a_P+6)mN+a_Q.
		\end{equation}
		In particular, for words with the prescribed letter counts their degree is at most $(2m+6)mN+(N+1)m$.
		For arbitrary words of length at most $\ell$, all cross products and the factors $t^2,J,L,U,V,U\pm V,W$ required to be nonzero have degrees at most
		\begin{equation}\label{eq:specialization-budget}
			(\ell+6)mN\le\ell^2,
		\end{equation}
		since $\ell=(N+3)m$ and $m\ge2$.

		\emph{The field.}
		We can use any defining polynomial of degree $n$.
		Fix an admissible $n>\ell^2$ and a monic irreducible polynomial of degree $n$ over $\F_p$, constructing one if necessary by Shoup's deterministic algorithm~\cite[Thm.~3.2]{Shoup} in polynomial time in $n$ for fixed $p$.
		If a trace $t$ with $\F_p(t^2)=K$ is prescribed, use it.
		Otherwise we choose $t=v+v^{-1}$ with $v$ of degree $n$ over $\F_p$, as follows.
		Let $\alpha$ be the residue class of the indeterminate in $K$.

		For $v=\alpha+i$ and $t=v+v^{-1}$, at most one $i\in\F_p$ fails to give $\F_p(t^2)=K$.
		Indeed, the setwise stabilizer of the conjugates of $\alpha$ in $\mathrm{PGL}_2(\F_p)$ is cyclic by Reis's theorem~\cite[Thm.~1.3, Lem.~3.2(i)]{Reis}, since $n>2$.
		For each failure, some nonidentity automorphism of $K$ fixes $t^2$ and thus sends $v$ to $-v$ or $\pm v^{-1}$.
		Consequently, the stabilizer contains one of the involutions
		\[
		z\mapsto-z-2i\ \text{ or }\ z\mapsto\frac{\pm1}{z+i}-i,
		\]
		omitting the first in characteristic two.
		Distinct $i$ give distinct involutions by their poles or constant terms, and a cyclic group has at most one involution.
		Test $i=0,1$ in order by linear algebra over $\F_p$ and take the first successful choice.

		In either case, no nonzero polynomial over $\F_p$ of degree at most $\ell^2<n$ vanishes at $t^2$.
		The factors $t^2,J,L,U,V,U\pm V,W$ are nonzero polynomials by~\eqref{eq:physical} and the nonconstancy of $x$.
		Thus specialization preserves all tests for projective equality.
		By~\eqref{eq:physical}, all block parameters are defined and $x,x\pm1,c,d,w_0,z_0$ are nonzero.
		Since $Z=(t^2-4)^{N-1}$ and $\F_p(t^2)=K$, we have $[\F_p(Z):\F_p]\ge n/(N-1)>m$.

		\emph{The square root.}
		For $p=2$, let $\chi\coloneq F(c^2)/G(c^2)$.
		For odd $p$, choose $\iota\in K$ with $\iota^2=-1$ and let
		\[
		\chi\coloneq\iota\left(\frac{\mathcal A(Z^2)}{\mathcal B(Z^2)}\right)^{(1+h)/2}.
		\]
		For odd $p$ both square roots of $-1$ lie in the kernel of $z\mapsto z^{p^2}-z$, which we can enumerate by linear algebra for fixed $p$.
		Thus $\chi^2=x$ by Frobenius for $p=2$ and by~\eqref{eq:odd-form} for odd $p$.
		All choices are independent of $X$ and $Y$.
		For the direct encoding of Section~\ref{sec:stage-poly}, the following computation gives a degree polynomial in the circuit size.
	\end{proof}

	\subsection{Polynomial size}
	\label{app:size-bounds}

	For a circuit of size $s$, take the least even degree exceeding $\ell^2$.
	Then $N=O_p(m^3)$, $\ell=O_p(m^4)$, and $n=O_p(m^8)$.
	For the direct encoding, Appendix~\ref{app:structured-proof} gives $D=O(s^2)$ in characteristic two and $D=O_p(s^4)$ in odd characteristic.
	Thus $n=O(s^{16})$ and $n=O_p(s^{32})$, respectively.

	Already the three phases of the routing construction of Alon, Chung, and Graham~\cite[Thm.~4]{ACG} in Lemma~\ref{lem:grid}, with $r=1$ and $b$ a sufficiently large constant multiple of $s$, give $n=O_p(s^{16})$ in every characteristic.
	For $b=4$ and $r=\lceil\log_4(\Gamma_0s)\rceil$, with $\Gamma_0$ sufficiently large, the least even degree at least $\Gamma_p(4^{r+1}g_p(r))^8$ in Section~\ref{subsec:common-pair} gives $n=s^8(\log s)^{8+o(1)}$ for $p=2$ and $n=s^8(\log s)^{24+o(1)}$ for odd $p$.
	For fixed $r$ we can take $n=O_{p,r}(s^{8+8/r})$ as in Section~\ref{subsec:fixed-formulas}.
	The constructions and both maps take polynomial time in $s$, or in $s$ and $n$ if a larger admissible degree is prescribed.

	\section{One pair for all circuits of bounded size}
	\label{app:grid}

	\begin{lemma}\label{lem:phase-labels}
		Let $r,k\ge1$.
		Given $2r+1$ pairwise disjoint sets of size at most $k$ in cyclic order, we can label their elements $i$ in polynomial time in $r,k$ by distinct pairs of positive integers $(\rho_i,t_i)$ with
		\[
		\rho_i=O(k^2)\text{ and } t_i\le r\exp\bigl(O(\sqrt{\log(2r)\log(2k)}+\log(2k))\bigr).
		\]
		For distinct elements $i,j$ in the same or consecutive sets, we have $\rho_i\ne\rho_j$, and the pair $(\rho_i-\rho_j,t_i-t_j)$ determines $(i,j)$ among all ordered pairs.
	\end{lemma}

	\begin{proof}
		Take $4k$ colors $\rho_i$ of the form $1+3a$, where the $a$ form a Sidon set in $[1,O(k^2)]$ as in Appendix~\ref{app:local-coefficients}.
		Use distinct colors within each set.
		Reserve disjoint sets of colors for the first and last sets and alternate two further disjoint sets of colors in between.
		Let $\rho_{\max}$ be the largest available color.
		Take the least positive integers $\nu$ and then $q$ with $(2\rho_{\max})^{\nu^2}\ge2r+1$ and $q^\nu\ge2r+1$, respectively.
		Index the sets by the first $2r+1$ vectors of the reflected $q$-ary Gray code of dimension $\nu$~\cite[\S~3.19]{Mutze}.
		Adapting Behrend's construction~\manycite{{Behrend}{p.~331},{AB}{Lem.~A.1}}, let $B\coloneq2\rho_{\max}q$ and, for $i$ in the set indexed by $x$, let
		\[
		t_i\coloneq1+\rho_i\left(\sum_{j<\nu}x_jB^j+\|x\|^2B^\nu\right).
		\]
		We have $t_i\le 3\rho_{\max}\nu q^2 B^\nu\le r\exp(O(\nu\log(2\rho_{\max})))$, since $q^\nu\le 2^\nu(2r+1)$ and $q\le 2(2\rho_{\max})^\nu$.
		The asserted bound follows from $\nu\le1+\sqrt{\log(2r+1)/\log(2\rho_{\max})}$.

		The labels are distinct: for a fixed color, the base-$B$ digits of $(t_i-1)/\rho_i$ determine the Gray-code vector.
		By the Sidon property, the difference $\rho_i-\rho_j$ of distinct colors determines the ordered pair $(\rho_i,\rho_j)$.
		For a pair from the last and first sets, this suffices, since those colors occur only in those sets.
		Otherwise the indices $x,y$ in question satisfy $\|x-y\|\le1$ by the Gray code.
		Since the first $\nu$ digit differences have absolute value less than $B/2$, the difference $t_i-t_j$ determines $v\coloneq\rho_i x-\rho_j y$ and $z\coloneq\rho_i\|x\|^2-\rho_j\|y\|^2$.
		Thus it determines $\rho_i\rho_j\|x-y\|^2=\|v\|^2-(\rho_i-\rho_j)z$.
		Every competing pair therefore has distance at most one, so $v\equiv x-y\pmod{3}$ determines $x-y$ and then $x,y$ since $\rho_i\ne\rho_j$.
	\end{proof}

	Let $r\ge1$ and $b\ge4$ be integers, and let $M\coloneq b^r$.
	We use NAND circuits with at most $M$ gates and at most $M$ inputs, including constants and unused inputs.
	We assume that the output is a gate output, counting any gates added to ensure this in the given bound.

	\begin{lemma}\label{lem:grid}
		We can choose the polynomials $F$ and $G$ and the integer $w$ in Lemma~\ref{lem:param} simultaneously for all these circuits, with $m=2(D+w)=O_p(bM g_p(r))$, where $g_p$ is defined in Section~\ref{subsec:common-pair}.
		Only $X$ and $Y$ depend on the circuit and the prescribed inputs.
		All constructions and both directions of the bijection take polynomial time in $M$.
	\end{lemma}

	\begin{proof}
		\emph{The wiring of a circuit.}
		For a related reduction of circuit satisfiability to local tests on a fixed layered graph, see Ben-Sasson et al.~\cite[Prop.~6.5, Rem.~6.7]{BGHSV}.
		Here each accepting input must extend uniquely to an assignment satisfying all the tests, and the offsets between sites must be prescribed.

		Number the $M$ points of $\{0,\dotsc,b-1\}^r$ from zero in base $b$, with digit $i$ of weight $b^{i-1}$ for $1\le i\le r$.
		At point $x$, reserve positions $(x,1)$ and $(x,2)$ for the arguments of a NAND gate, $(x,3)$ for its value, and $(x,4)$ for a circuit input.
		Assign the inputs to successive points, starting with the $d$ data inputs, and the gates to successive points starting again at zero.
		Prescribe the constants and require the output to be one.
		Set both arguments of each unused gate and the fourth bit at every point without an input to zero.

		For each input or gate output, group its position with the argument positions reading it.
		Leave the other positions in singleton classes.
		As in the copy test of Gabizon, Williamson, and Ciobotaru~\cite[\S~5.2]{GWC19}, take the permutation cycling each class in lexicographic order.
		The wiring conditions require precisely that the permutation fix the assignment.
		For example, an input at $x$ used only as both arguments of the gate at $y$ gives the cycle $\bigl((x,4)\,(y,1)\,(y,2)\bigr)$.

		Regard the positions as the vertices of the Cartesian product of $r$ paths on $b$ vertices each and one path on four vertices.
		Iterating the construction of Alon, Chung, and Graham~\cite[Thm.~4]{ACG}, we can route the permutation in $2r+1$ phases, using the coordinates in the order $1,\dotsc,r,r+1,r,\dotsc,1$.
		By the path bound~\cite[p.~518]{ACG}, each phase has at most $b$ steps interchanging disjoint pairs of neighbors in that coordinate.
		The perfect matchings and odd-even sorts take polynomial time.

		Record each phase in $2b$ rows, one for its input and one after each step, repeating the final row to fill unused rows.
		Require the last row of each phase to equal the first row of the next, cyclically.
		All rows are determined by the first, and the closing equality imposes precisely the wiring conditions.

		\emph{Local equations.}
		For each phase, read the bits in each of the four positions row by row, in order of the points within each row.
		This gives four tracks of length $L\coloneq2bM$.
		Number the rows from zero and assign to point $x$ in row $v$ the site number $j\coloneq vM+x$.
		A bit at site $j$ copies the bit at $j+\eta$ in a prescribed source track.
		The first row copies the preceding phase's last row, with $\eta=L-M$.
		Otherwise it copies the preceding row.
		For a digit of weight $b^a$, the possible offsets are $-M$ and $-M\pm b^a$.
		In phase $r+1$ only the track can change, with $\eta=-M$.

		For each possible source track and offset, make a copy on the full overlap and extend it by zero.
		One fixed Boolean relation at each site requires each of the four bits to equal the copy selected by its control bits and imposes the NAND equation when enabled.
		For each of the four bits include two further control bits, a flag and a value.
		When the flag is one the bit must equal the value.
		Prescribe every control at every site.
		Enable NAND and impose the initial prescriptions only on the first row of the first phase.
		Use value zero for disabled flags.
		In particular, the first $d$ values for position four in this row are the data, with flags one.

		For each receiving track there are at most four possible pairs of a source track and an offset, including the copy from the preceding phase.
		Thus by Section~\ref{sec:gate} and Lemma~\ref{lem:local-coefficients}, the number of tracks and families per phase is bounded in terms of $p$ alone, and all auxiliary bits are uniquely determined.
		For fixed $p$ and $r$, the list of tracks and families is independent of $b$, though the offsets depend on $b$.
		Local equations hold at every site and copy equations link distinct tracks over the full overlap, using the source complement and right side one for odd $p$.
		Use one unary family per track for prescriptions, including zero extensions and the values of the controls.
		For fixed $p$ and $r$, choose the order of the tracks and families and the labels below independently of $b$ and of the circuit.
		Retain each family and its summands even when no sites are prescribed.
		The prescribed sites are now fixed, and varying the data changes just the $d$ indicated right sides.

		\emph{Positions of the tracks.}
		For odd $p$, label the tracks of each phase by Lemma~\ref{lem:phase-labels}.
		For $p=2$, label instead each pair of tracks in~\eqref{eq:pairs-at-once} and each family of affine equations, assigning a copy equation to the receiving phase.
		Let $\rho_{\max}$ be the largest color, $R_0$ the least power of $p$ greater than $2(10L\max_i t_i+L)$, and $a_i\coloneq\rho_iR_0-10Lt_i$.
		Then $R_0\le Lr\exp(O_p(\sqrt{\log(2r)}))$.
		Differences $a_i-a_k$ with unequal color differences are separated by at least $R_0-20L(\max_i t_i-1)>22L$.
		For equal color differences the spacing between distinct values is at least $10L$.
		For distinct $i,k$ in the same or consecutive phases, the difference $a_i-a_k$ therefore determines $(i,k)$ among all pairs.

		\emph{Characteristic two.}
		For $w_*\coloneq3(\rho_{\max}+1)R_0$ and $w\coloneq2w_*$, store pair $i$ in two intervals of length $L$ starting at $a_i$ and $a_i+w_*$.
		These intervals are disjoint.
		With unused coefficients zero as required below, the conditions $W_lW_{l+w_*}=0$ for $l<w_*$ are exactly the pair tests.

		For family $f$, write its equations as
		\begin{equation}\label{eq:shift-family}
			\sum_{(i,\epsilon,\eta)} W_{a_i+\epsilon w_*+\eta+j}=c_j
			\text{ for }j\in E_f\subseteq[0,L),
		\end{equation}
		where $\epsilon=0,1$ selects the track and $\eta$ is its offset, with $|\eta|<L$.
		In the notation of Appendix~\ref{app:polynomial-forms}, let $d_f\coloneq8b_0+w+a_f$.
		For each summand add $S^{d_f-a_i-\epsilon w_*-\eta}$ to $G$.
		For each $j\in E_f$ set the coefficients of $E$ and $Y$ at $d_f+j$ to $1$ and $c_j$, respectively.

		Even for unrestricted $W$ the added exponents of $G$ lie between $8b_0$ and $8b_0+2w$, so the products end before $8b_0+3w<10b_0$.
		Take block $10$ of $G$ to be $1$, that of $E$ to indicate the unused positions of $W$, and that of $Y$ to be zero.
		This forces the required zeros.

		At a test position $d_g+j$ a term from family $f$ multiplying a bit from track $(k,\epsilon')$ can contribute only if
		\[
		\big|(a_f-a_i)-(a_g-a_k)+(\epsilon'-\epsilon)w_*\big|<2L.
		\]
		Since $0<a_i<\rho_{\max}R_0$, we have $\epsilon=\epsilon'$.
		The separation and uniqueness of the differences give $f=g$ and $i=k$.
		Thus disjointness in~\eqref{eq:binary} imposes precisely~\eqref{eq:shift-family}.

		The tests share the region after block~7.
		Block~10 ends below $11b_0$, so the tests and this block interfere neither with the initial eight blocks nor with the correction term at $h_0=12b_0$.
		Complete the construction as in Appendix~\ref{app:structured-proof} with this $h_0$.
		Thus $m=O(R_0)$.
		For fixed $r$ and $b$ a power of two, $R_0$ and $b_0$ are fixed multiples of $bM$.
		For all sufficiently large $b$, the polynomials $F$ and $G$ have a fixed number of terms with fixed coefficients and exponents that are integer polynomials in $b$ of degree at most $r+1$.
		Since $D$ is the maximum of two fixed affine functions of $bM$ with positive slopes, the integer $m$ is eventually affine in $bM$ with positive slope.

		\emph{Odd characteristic.}
		Store track $i$ in the interval of length $L$ starting at $a_i$, and take $w\coloneq2(\rho_{\max}+1)R_0$.
		Apply the test of Appendix~\ref{app:local-coefficients}.
		The required uniqueness of differences follows from Lemma~\ref{lem:phase-labels}.
		Outside the prescribed sites at most one term is defined, since a local family tests all sites, a copy family tests the full overlap, and a unary family has just one term.
		Only $X_0$ depends on the circuit and the data.

		\emph{The shifts in~\eqref{eq:odd-Y}.}
		For every term of a family, the integer $a_i+\eta_i$ lies strictly between $(\rho_i-1/2)R_0$ and $\rho_iR_0$.
		Since the colors within each family are distinct and the centers are $2w$ apart, the exponents of $F_0$ differ pairwise by more than $R_0/2$.
		This holds also for $\mathcal B=1-S^u+F_0$ when $u$ is the least power of $p$ greater than $100m_0$.
		Take $h\coloneq pu/R_0$, a power of $p$.
		The shifts therefore differ by more than $pu/2>u+w$.
		Since there are $O(r)$ families, we have $m_0=O_p(rR_0)$ and $h=O_p(r)$.
		Thus $D=(1+h)u=O_p(r^2R_0)$, giving the asserted bound for $m$.

		Finally, fix $r$ and let $b$ run through powers of $p$.
		Then $R_0$ is a fixed multiple of $bM$.
		The exponents of $F_0$ are integer polynomials in $b$ of degree at most $r+1$.
		Since one of these polynomials is eventually maximal, the quotient $m_0/R_0$ is eventually constant or approaches its limit from one side.
		Thus $u/R_0$ and $h$ are eventually constant, and $m$ is a fixed positive multiple of $bM$.
		By Frobenius, each of $F$ and $G$ is a product of two polynomials with a fixed number of terms, fixed coefficients, and exponents that are integer polynomials in $b$ of degree at most $r+1$.
		The same holds after expansion for all sufficiently large $b$, since distinct exponent polynomials agree for only finitely many $b$.
		In both constructions the parameters and the two maps can be computed in polynomial time in $M$.
	\end{proof}

	\section*{Use of AI tools}

This paper grew out of intensive exploration, with the aid of AI, of problems related to SL2 hash.
We began with cryptography-related questions and arrived at the complexity questions studied here.
ChatGPT (OpenAI) and Claude (Anthropic) were used extensively to explore mathematical ideas,
obtain quantitative bounds, and find citations that replace proof steps.

\end{document}